# Continuous twist engineering of moiré photonic bilayers

*Rafael Luque Merino[1,*], Nicolò Galizia[1], Juan J. Alvarez-Serrano[2], Thomas Pucher[1], Juan Ramón Deop-Ruano[2], Alejandro Manjavacas[2], Álvaro Blanco[1,*] and Andres Castellanos-Gomez[1,*]*

*[1]Instituto de Ciencia de Materiales de Madrid (ICMM-CSIC), Madrid, E28049, Spain*

*[2]Instituto de Química Física Blas Cabrera (IQF), CSIC, 28006 Madrid, Spain*

rafael.luque@csic.es

a.blanco@csic.es

andres.castellanos@csic.es

# Abstract

Moiré superlattices provide a powerful route to engineer photonic dispersions, but experiments have largely relied on static, fixed twist angles. Here, we introduce a platform for continuous twist control of moiré photonic crystals, in which two photonic crystal slabs are brought into contact and their relative twist angle is continuously varied while the optical response of the bilayer is monitored *in situ*. Reflection spectroscopy reveals a rich landscape of optical resonances that disperse, cross and reorganize with twist angle. A momentum-folding model links the measured resonance landscape to the underlying photonic dispersion and identifies contributions from multiple moiré reciprocal shells, showing that the moiré superlattice acts as a continuously tunable momentum coupler. Near alignment, the response becomes strongly registry-dependent, consistent with quasi-bound states in the continuum activated by lateral displacement. These results establish continuous twist control as a practical experimental degree of freedom for moiré photonics and provide a versatile route to reconfigurable nanophotonic devices.

# Main text

## Introduction

The emergence of moiré physics in photonics has opened new routes for engineering optical states beyond the constraints of conventional photonic crystals (PhCs). Inspired by the discovery of correlated electronic phases and flat bands in twisted van der Waals materials (*1*, *2*), rotationally mismatched photonic lattices have been explored as artificial superlattices with novel optical properties (*3–5*). Unlike atomic lattices, whose structure is largely intrinsic to the constituent materials, photonic lattices and their interactions can be deliberately designed, allowing moiré phenomena to be engineered across a broad range of length and energy scales (*6*, *7*).

In twisted PhC bilayers, the superposition of two lattices with a relative rotation generates a long-range moiré modulation that reshapes the optical dispersion through band folding and interlayer hybridization (*4*, *8–11*). These effects have motivated extensive theoretical and experimental work, including the design of photonic flat bands, slow-light phenomena, chiral optics, twist-tunable guided resonances, and twist-coupled bound states in the continuum (BICs) (*7*, *12–22*).

Despite these advances, most experimental studies have relied on static structures fabricated at a discrete set of predefined twist angles. Such measurements have provided valuable snapshots of moiré-induced band folding (*7*, *8*), light localization (*13*) and flat-band formation (*23*, *24*), but they typically probe isolated angular configurations, discrete commensurate supercells or fixed bilayer geometries. Directly tracking how the response of a photonic bilayer evolves with twist angle remains challenging, motivating the development of experimental platforms for *in situ* twisting (*25*, *26*).

Recently, a MEMS-integrated architecture for twisted PhC bilayers addressed this challenge from a device-engineering perspective, enabling dynamic control of the twist angle and the interlayer gap (*27*), and demonstrating adaptive spectro-polarimetric hyperimaging and chirality control on a compact chip (*15*, *28*). Monolithic MEMS integration, however, ties each device to a specific nanofabrication process, material stack and actuator geometry. Exploratory moiré photonics therefore calls for a complementary approach, in which independently fabricated PhC slabs can be manipulated, assembled and continuously rotated using the broadly available deterministic-transfer infrastructure developed for van der Waals materials (*29*). Although a related twisting method for van der Waals heterostructures has been reported (*30*), this capability has not been combined with simultaneous optical characterization of a photonic bilayer.

Here, we realize a moiré photonic crystal platform with continuous *in situ* control of the relative twist angle between two coupled silicon nitride PhC slabs. By varying the twist angle while recording micro-reflectance spectra from the same twisted interface, we map the complete twist evolution of the optical response within a single device. The spectra reveal a complex resonance landscape that evolves continuously and recurs periodically with twist angle, including signatures of higher-order moiré scattering at large rotational mismatch. This behavior is captured by a moiré-mediated momentum-folding model, showing that the bilayer acts as a twist-tunable momentum coupler between normally incident light and finite-momentum guided resonances of the constituent PhC slabs. Near rotational alignment, the bilayer enters a distinct regime where its optical response is characterized by quasi-BIC resonances sensitive to the interlayer lateral displacement.

## A dynamically reconfigurable platform for moiré photonics

Our experimental platform (**Fig. 1a**) adapts the deterministic polymer-stamp transfer architecture commonly used for assembling van der Waals heterostructures to the requirements of reconfigurable moiré photonics. The system combines an upright reflected-light microscope, a transparent polymer stamp holding the upper photonic-crystal slab, and an eccentricity-compensated motorized rotation stack supporting the lower slab. Unlike conventional dry-transfer systems (*31*), which are primarily used to assemble structures at a fixed relative angle, this platform enables continuous twist angle control after contact while maintaining optical access to the same region of interest.

The upper PhC slab is mounted on a polymer stamp with manual in-plane alignment and motorized vertical approach. The lower PhC slab is mounted on a rotation stack composed of a coarse XY positioning stage, a motorized rotator and a fine XY centering stage. The fine centering stage is used to place the region of interest of the lower PhC slab on the mechanical axis of rotation, minimizing lateral runout during twist angle sweeps (*32*).

To validate the eccentricity correction, we track the center of a lithographically defined alignment mark during rotation **(inset, Fig. 1a**). After centering the mark with the fine XY stage mounted on the rotator, the mark’s center exhibits a radial deviation below 2 μm over a 120° rotation (see **Fig. S1**), much smaller than the diameter of the optical collection spot ($\sim$ 20 μm). Thus, one can optically probe the same region during continuous twist angle sweeps, enabling in situ optical measurements of reconfigurable moiré photonic structures.

As building blocks for the twisted PhC bilayer, we use suspended silicon nitride ($SiN_x$) membranes patterned with a triangular lattice of air holes (**Fig. 1b**). Each membrane consists of a 300 nm thick $SiN_x$ film with a triangular lattice of holes with pitch $a = 400$ nm and hole radius $r = 50$ nm (**inset Fig. 1b**). While these structures are commercially available as TEM support membranes, their periodic hole array also forms a photonic crystal. Their free-standing geometry facilitates deterministic manipulation and stacking using polymer-stamp transfer methods.

The suspended holey $SiN_x$ membrane is first removed from its TEM support frame using a nitrocellulose-assisted transfer process (*33*) and deposited onto a $Si/SiO_2$ substrate. The membrane is subsequently divided into smaller photonic crystal fragments by controlled mechanical fracturing (*34*) under an optical microscope. Once isolated, the PhC fragments can be individually picked up, positioned, and stacked to form the bilayer. See **Supporting Information** (**SI**) for details about the fabrication workflow.

First, we place our bottom PhC slab at the center of rotation (**Fig. 1c**). Then, a second PhC slab is picked up using a PDMS/PVC polymer dome, as shown in **Fig. 1d**. The two slabs are then aligned and brought into contact, gently lowering the top PhC slab with the motorized stage (**Fig. 1e**). We aim to keep the polymer contact area confined to the top slab, so the bottom PhC slab is mechanically decoupled from the stamp and free to rotate. Optical spectroscopy is performed within the collection spot, centered on the twisted interface between the two PhC slabs.

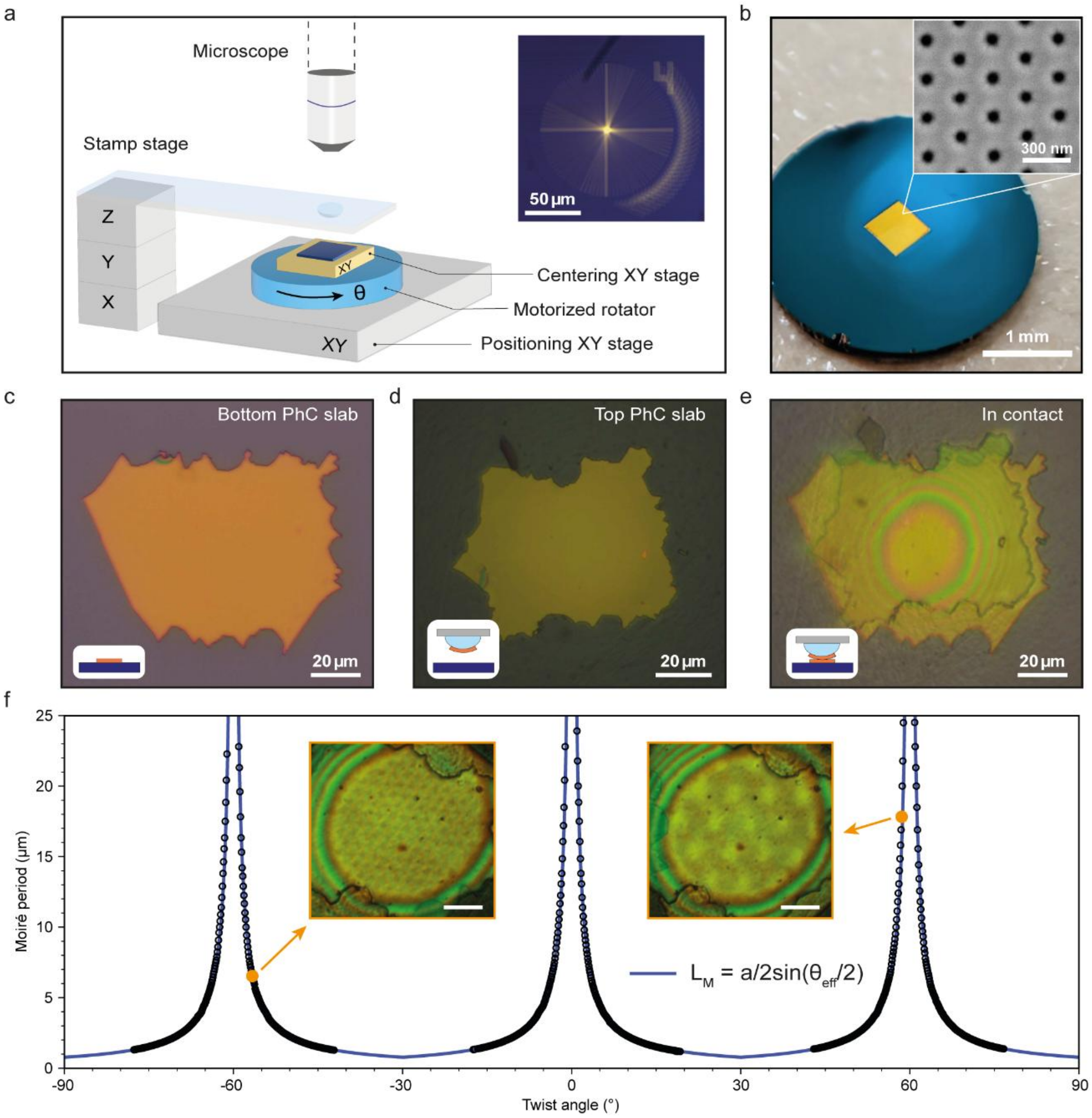

***Figure 1. A platform for continuous twist control in moiré photonics.*** *(a) Schematic of the experimental setup, composed of a stamp stage and an eccentricity-corrected substrate stage, placed under an optical microscope. Inset: superposition of optical images of a lithographic alignment mark acquired during a 120° rotation cycle. (b) Optical image of a suspended PhC slab composed of a holey* $SiN_x$ *membrane. Inset: SEM micrograph of the* $SiN_x$ *membrane, featuring a triangular lattice of holes with pitch* $a = 400$ *nm and hole radius* $r = 50$ *nm. The membrane thickness is 300 nm. (c) Optical image of the bottom PhC slab transferred onto a* $Si/SiO_2$ *substrate. (d) Optical micrograph of the top PhC slab after dry-pickup using a polymer stamp. (e) Optical image of the bilayer after contact. (f) Moiré superlattice period as a function of twist angle, extracted from the optical images. The solid line represents the geometrical prediction* $L_M = \frac{a}{2sin(\theta_{eff}/2)}$*, where* $\theta_{eff}$ *is the angular distance to the nearest 60° alignment.*

Once in contact, the bottom slab is rotated to introduce an interlayer twist angle between the two PhC slabs, creating a moiré superlattice. The period ($L_M$) of the moiré superlattice lands in the micrometer scale, which allows us to resolve it optically (**insets of Fig. 1f)**. We vary the twist angle across a 180° rotation (in steps of $\Delta\theta$ = 0.1°) and perform a two-dimensional fast Fourier transform to extract $L_M$ at each angle (**Fig. 1f**).

The evolution of $L_M$ versus twist angle θ follows the geometric relation $L_M = \frac{a}{2sin(\theta_{eff}/2)}$, where $\theta_{eff}$ is the angular distance to the nearest 60° alignment. The experimentally obtained moiré period exhibits a clear 60° periodicity, as expected from the sixfold rotational symmetry ($C_6$) of the triangular PhC lattice. The moiré superlattice evolves smoothly throughout the rotation, indicating that the PhC slabs remain free to rotate relative to one another and do not exhibit angular locking (see **Supporting Videos**).

## Continuous mapping of twist-dependent photonic resonances

Having established continuous mechanical control of the twist angle, we next probe how the optical response of the bilayer evolves during rotation. **Figure 2a** shows the micro-reflectance configuration (*35*) used to acquire spectra from the overlap region of the two PhC slabs while the lower slab is rotated *in situ*. Broadband light is focused onto the bilayer through the microscope objective, and the reflected signal is sent to a spectrometer, allowing the reflectance spectrum to be recorded as a function of twist angle. We employ a cross-polarized configuration, which suppresses the specular reflection background (including Fabry-Pérot interference) and enhances resonant scattering from the photonic crystal modes.

**Figure 2b** compares representative spectra from an unpatterned $SiN_x$ slab, a single PhC slab and the twisted PhC bilayer at two distinct twist angles ($\theta \approx 0°$ and $\theta = 30°$) within the visible range (photon energies of 1.8-2.5 eV). The bare $SiN_x$ membrane (gray) shows only a very weak optical response in this spectral range, while the single PhC slab (blue) exhibits reflectance peaks corresponding to guided mode resonances associated with the periodic hole lattice (*36*, *37*).

The twisted PhC bilayer exhibits a markedly modified response compared to the single PhC slab. Near perfect rotational alignment ($\theta \approx 0°$, red), the main resonance around 2.16 eV develops a high-energy shoulder, the satellite peak around 2.08 eV shifts to higher energies and the reflectance peaks between 1.85 and 2.05 eV gain prominence and develop finer structure. Conversely, at a twist angle of $\theta = 30°$ (gold), corresponding to maximal rotational mismatch, the primary resonance shifts to higher energy while the low-energy peaks are strongly suppressed. The bilayer response is therefore not simply the sum of two independent slabs: as we demonstrate below, the twist angle activates moiré-mediated momentum transfer that reshapes the optical spectrum.

To follow this evolution continuously, we record reflectance spectra while tuning the twist angle over a 120° angular range (**Fig. 2c)**. We identify broad, slowly varying peaks, associated with the single PhC slab modes, as well as a fainter set of narrow and strongly twist-dependent features. The optical response exhibits the same 60° recurrence observed for the real-space moiré period.

To better identify these fine twist-dependent resonances, we compute the spectral derivative of the reflectance intensity dI/dE (see **SI** for details on the signal processing). Hereafter, we will use the dimensionless normalized frequency scale ($a/\lambda$, with $\lambda$ the photon wavelength in vacuum and $a$ the lattice pitch) where the resonances of interest lie between $a/\lambda = 0.55$ and $a/\lambda = 0.80$.

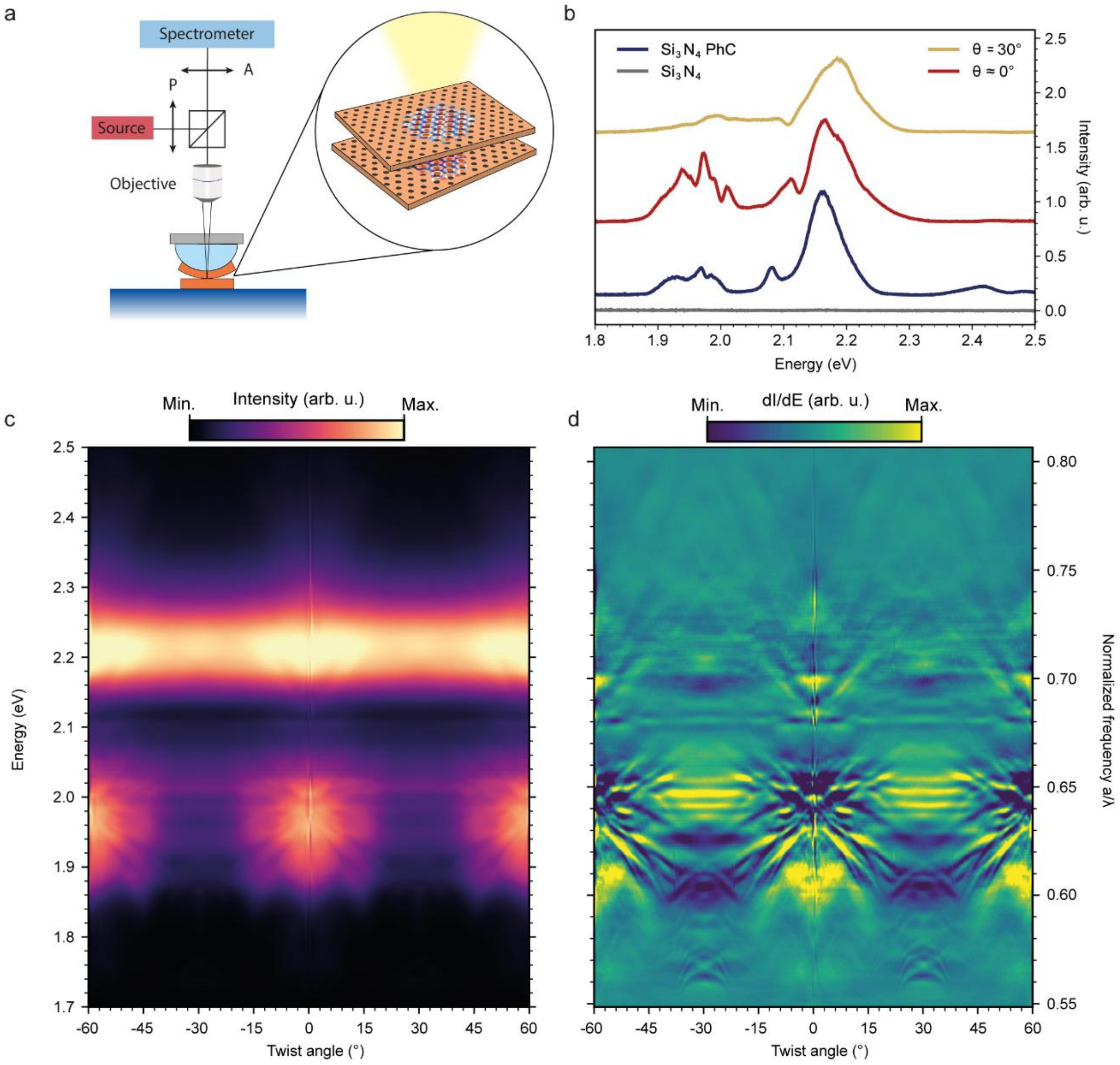

***Figure 2. Continuous twist-resolved reflectance spectroscopy of a PhC bilayer.*** *(a) Schematic of the micro-reflectance spectroscopy setup. Inset: Schematic representation of a twisted PhC bilayer. (b) Micro-reflectance spectra acquired from an unpatterned* $SiN_x$ *slab (gray), a single* $SiN_x$ *PhC slab (blue) and the twisted PhC bilayer for* $\theta \approx 0°$ *(red) and* $\theta = 30°$ *(gold). The twisted PhC bilayer exhibits additional resonances and substantial spectral reshaping compared with the single PhC slab. (c) Reflectance intensity of the twisted PhC bilayer as a function of photon energy and twist angle across a 120° rotation. (d) Spectral derivative of the reflectance intensity,* $\mathrm{d}I/\mathrm{d}E$*, exhibiting multiple twist-dependent resonances. The right axis shows the corresponding normalized frequency. All spectra were acquired in a cross-polarized configuration.*

The derivative map (**Fig. 2d**) reveals a rich set of twist-dependent resonances that evolve continuously across the entire twist angle range. We identify four distinct groups of resonances. First, an X-shaped set of resonances emerges from $\theta = 0°$, between $a/\lambda = 0.62$ and 0.70, and fans outwards as the twist angle increases. Second, a low-frequency manifold of resonances appears around $a/\lambda = 0.58$ and is centered at $\theta = 30°$. Third, a set of resonances exhibits very weak angular dispersion, most clearly resolved near $a/\lambda = 0.65$. Finally, a narrow vertical feature is confined to the immediate vicinity of $\theta = 0°$. We examine the momentum-space origin of the first three groups in **Figs. 3** and **4**, and discuss the distinct response near-alignment in **Fig. 5**.

## Momentum-space origin of moiré photonic resonances

The rich resonance landscape presented in **Fig. 2** can be understood within a momentum-folding picture (*9*). In a single PhC slab, normally incident light is coupled to guided resonances by diffraction from the hole lattice, which supplies in-plane momentum through its reciprocal-lattice vectors (*36*, *37*). In a twisted PhC bilayer, the relative rotation between the two lattices generates moiré reciprocal vectors that provide an additional, twist-dependent in-plane momentum kick, giving access to finite-momentum regions of the single-slab band structure (*9*). The bilayer therefore acts as a continuously tunable momentum coupler: changing the twist angle selects the in-plane momentum at which the underlying guided modes are sampled.

To capture this behavior quantitatively, we use the semianalytical model developed by Lou *et al.* (*9*). In this framework, a resonance of the twisted PhC bilayer at twist angle θ is mapped onto the guided resonances of an effective single-slab system, evaluated at the in-plane wavevector $\boldsymbol{k}_{||} = \boldsymbol{k}_{inc} + \boldsymbol{G}_{(i,j)}^{\theta}$ where $\boldsymbol{k}_{inc}$ is the incident in-plane wavevector and $\boldsymbol{G}_{(i,j)}^{\theta}$ is a moiré reciprocal vector generated by the difference between reciprocal lattice vectors of the two rotated PhC slabs. While the calculations below consider normal incidence, the finite numerical aperture of the experiment (NA = 0.4) introduces a distribution of incident in-plane momenta around $\boldsymbol{k}_{inc} = 0$. Measurements performed with different numerical apertures show that this momentum spread affects the visibility of the large-angle resonances (see **SI**).

**Figure 3a** illustrates this construction for a representative twist angle of $\theta$ = 15°. The difference between the reciprocal lattice vectors of the two PhC slabs defines the representative first-shell moiré wavevector $\boldsymbol{G}^{\theta}_{(1,0)}$. This vector supplies the in-plane momentum required to couple incident light to slab modes at $\boldsymbol{k}_{inc} + \boldsymbol{G}^{\theta}_{(1,0)}$. There are six equivalent first-shell moiré wavevectors, related by the $C_6$ symmetry of the lattice. Since the first shell comprises the shortest $\boldsymbol{G}^{\theta}_{(i,j)}$ vectors, we initially focus on its contribution to the optical response. Within this momentum-folding picture, the twist-dependent optical response can be modeled by following the trajectory traced by $\boldsymbol{G}^{\theta}_{(1,0)}$ through reciprocal space as $\theta$ increases (**Fig. 3b),** thereby sampling the guided mode dispersion of the effective single-slab system (**Fig. 3c**).

We compute the single-slab dispersion using the guided-mode expansion method under a symmetric-cladding approximation (**Fig. 3c**) and apply the momentum-folding model to calculate the first-shell resonance spectrum of the twisted PhC bilayer. The calculated resonance map (**Fig. 3d**) reproduces several principal features of the experimental twist angle landscape (**Fig. 3e**), including the X-shaped cluster of resonances that emerges from $\theta$ = 0° and spans the low twist angle regime ($|\theta| \leq 15°$), as well as the weakly angle-dependent resonances. However, momentum transfer from first-shell moiré scattering does not capture the low-frequency resonance manifold centered at $\theta$ = 30° (highlighted in **Fig. 3e**), nor the sharp resonance near $\theta$ = 0°. We examine these two deviations separately in **Figs. 4 and 5**, respectively.

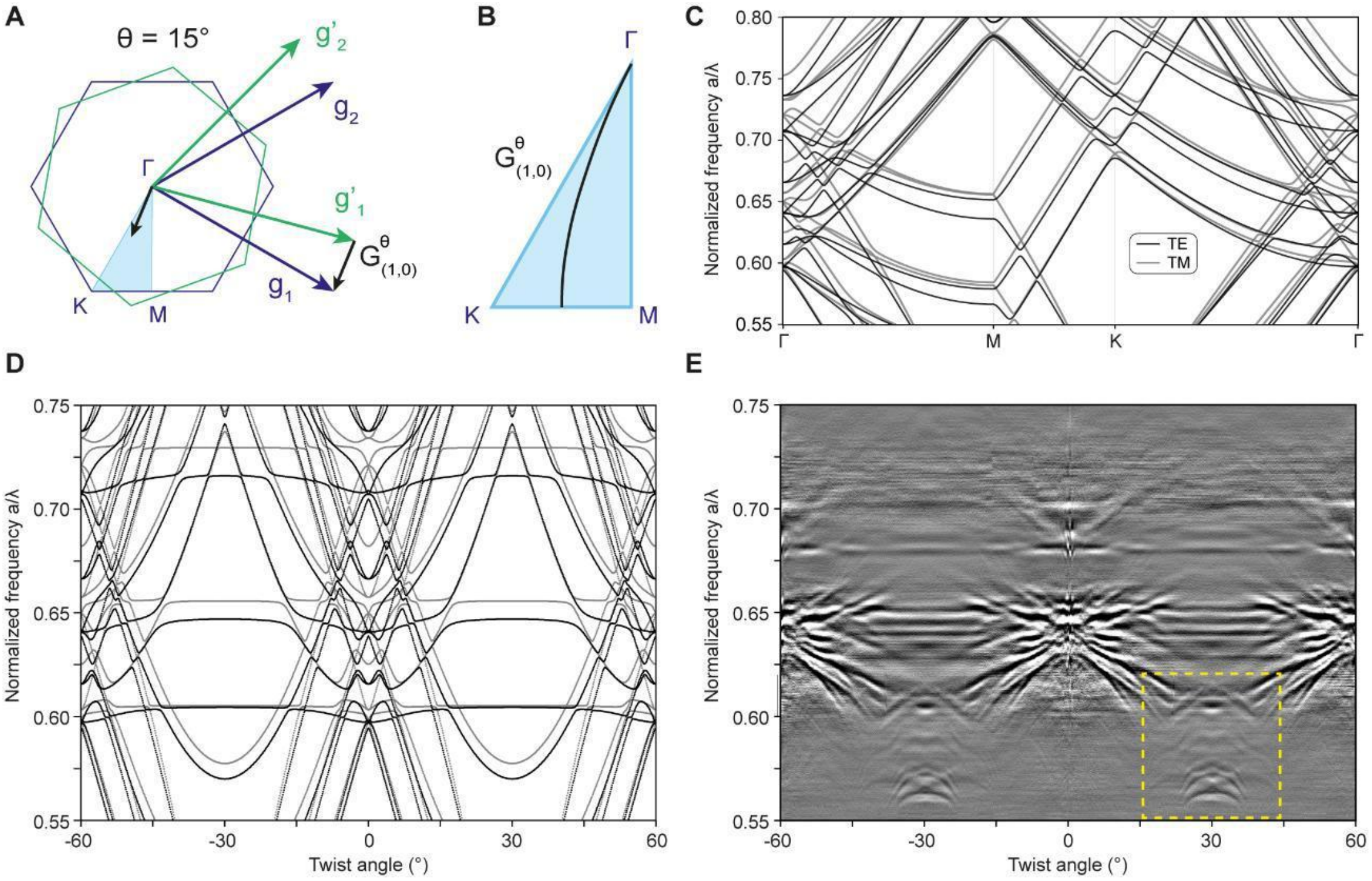

***Figure 3. First-shell momentum mapping of the twist-dependent resonances.*** *(a) Reciprocal-space representation of a twisted PhC bilayer at a representative twist angle of $\theta = 15°$. The reciprocal lattice vectors of the two PhC slabs ($\boldsymbol{g}_1, \boldsymbol{g}_2$ and $\boldsymbol{g}_1^{'}, \boldsymbol{g}_2^{'}$) generate a first-shell moiré wavevector $\boldsymbol{G}_{(1,0)}^{\theta} = \boldsymbol{g}_1 - \boldsymbol{g}_1^{'}$. (b) Trajectory of the first-shell moiré wavevector $\boldsymbol{G}_{(1,0)}^{\theta}$ across the irreducible Brillouin zone of a single PhC slab. (c) Calculated band structure of the effective single-slab system under the symmetric cladding approximation. TE- and TM-like modes are shown in black and gray, respectively. (d) First-shell resonance map of the twisted PhC bilayer, obtained by mapping the band structure in panel (c) using the first-shell moiré wavevector $\boldsymbol{G}_{(1,0)}^{\theta}$. (e) Experimental second derivative of the frequency-twist angle map. The yellow box highlights the resonance manifold near 30°.*

## Higher-order moiré scattering near θ = 30°

We first consider the low-frequency resonance manifold centered at $\theta = 30°$, where the twisted PhC bilayer forms a dodecagonal photonic quasicrystal (*38–41*). To describe this manifold, we extend the momentum-folding picture to the second shell of moiré wavevectors, defined by differences between second-shell reciprocal vectors of the two

PhC slabs. **Figure 4a** illustrates this construction for $\boldsymbol{G}^{\theta}_{(1,1)}$ at a representative twist angle θ = 15°. These second-shell moiré wavevectors have larger magnitude than their first-shell counterparts ($\left|\boldsymbol{G}^{\theta}_{(1,1)}\right| = \sqrt{3}\left|\boldsymbol{G}^{\theta}_{(1,0)}\right|$) and follow a different trajectory in reciprocal space as the twist angle varies (see **SI**).

The calculated map in **Fig. 4b** compares the resonance trajectories generated by first-shell momentum transfer, shown in black and gray, with those arising from the second shell, shown in red and light red. In this angular range, the first-shell contributions consist primarily of resonances with weak angular dispersion and two parabolic branches with minima at $\theta$ = 30°. Instead, second-shell momentum transfer generates additional resonances that intersect the parabolic branches around $a/\lambda \approx 0.605$, as well as a dense resonance structure between $a/\lambda \approx$ 0.56-0.59.

The same organization is observed experimentally (**Fig. 4c**): resonances intersect the first-shell parabolic branches, while a fine-structured manifold develops around $\theta$ = 30° at lower frequencies. We note that, in our experiment, the parabolic branches appear fainter than the surrounding resonances. The correspondence between these calculated second-shell trajectories and the measured resonances provides evidence that the 30° manifold originates from higher-order moiré momentum transfer.

Although higher-order scattering channels are often weaker than the first shell (*8*, *9*, *42*), their visibility is favored in our structure by the unit-cell geometry and direct interlayer contact. In particular, for the small hole-to-pitch ratio, $r/a = 0.125$, the second-shell Fourier amplitude remains approximately 80% of the first-shell value, providing a substantial higher-order scattering channel. Direct contact between the two PhC slabs also removes the additional evanescent attenuation that higher-spatial-frequency field components would experience across a low-index interlayer gap (*12*). Further discussion of the second-shell contribution is provided in the **SI**.

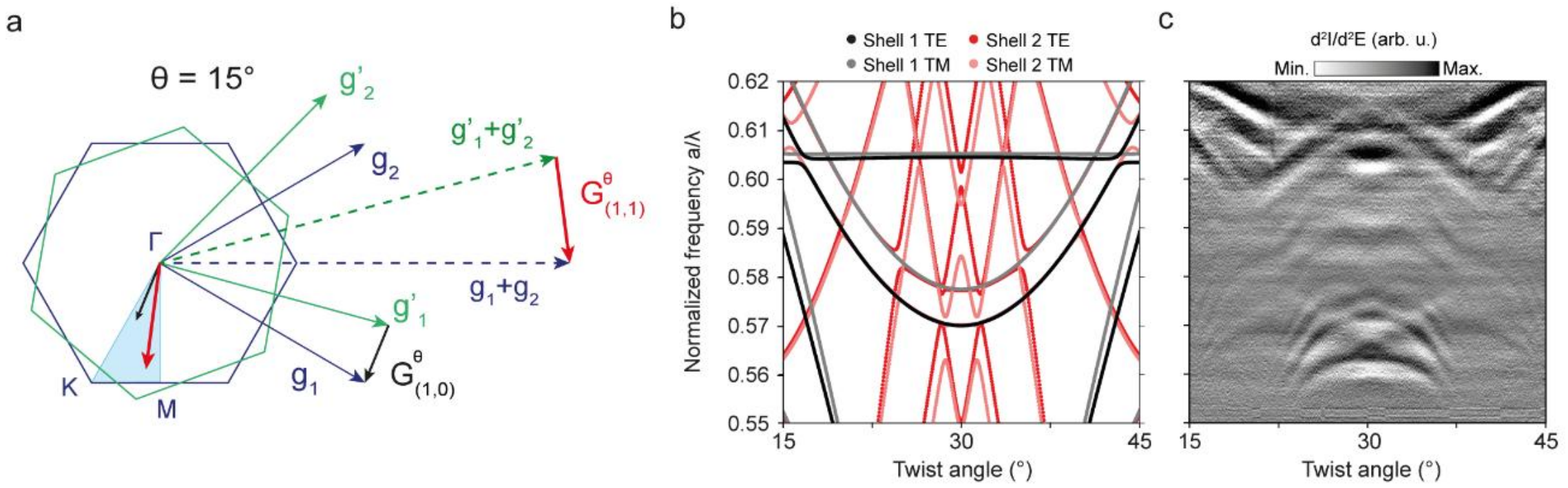

***Figure 4. Higher-order moiré scattering at large twist angles.*** *(a) Reciprocal-space construction of representative first- and second-shell moiré vectors at $\theta$ = 15°. The first-shell vector $G^{\theta}_{(1,0)}$ is shown in black and the second-shell vector $G^{\theta}_{(1,1)}$ in red. (b) Calculated resonances arising from first-shell momentum transfer (black and gray) and second-shell momentum transfer (red and light red). (c) Experimental resonance manifold corresponding to the region highlighted in Fig. 3e. The second-shell resonances account for the dense structure around the first-shell parabolic branches.*

## Registry-sensitive quasi-BIC response near rotational alignment

Although the momentum-folding picture successfully captures the resonance landscape for finite twist angles, it does not account for the response in the limit of perfect rotational alignment ($\theta$ = 0°). Here, the reflectance spectrum changes dramatically, departing from the moiré-driven evolution described above to exhibit a dense resonance pattern restricted to $|\theta| < 1°$ (center of **Fig. 2d, Fig. 5a**). This abrupt spectral transition recurs every 60° (**Fig. 5b**), but its detailed structure varies between different instances of alignment ($\theta$ = 0°, modulo 60°), as shown in **Fig. 5c**. Nominally equivalent rotational configurations produce distinct optical responses, pointing towards a degree of freedom beyond the twist angle, one that is not captured in the momentum-folding picture.

In this low-angle regime, the moiré period exceeds the physical dimension of the twisted interface, so the measurement no longer probes a well-defined moiré superlattice (*43*). Instead, the relative lateral displacement between the two slabs determines the bilayer’s optical response (*44–47*). In an ideal vertically-symmetric bilayer, the zero-offset registry ($\Delta X=\Delta Y=0$) preserves the out-of-plane mirror symmetry $M_z$, whereas a generic lateral displacement breaks it ($\Delta X \neq 0$ or $\Delta Y \neq 0$), see **Fig. 5d**. Since the lateral runout after a 60° rotation is generally incommensurate with the lattice pitch, each return to rotational alignment realizes a different registry configuration and, consequently, a distinct optical response.

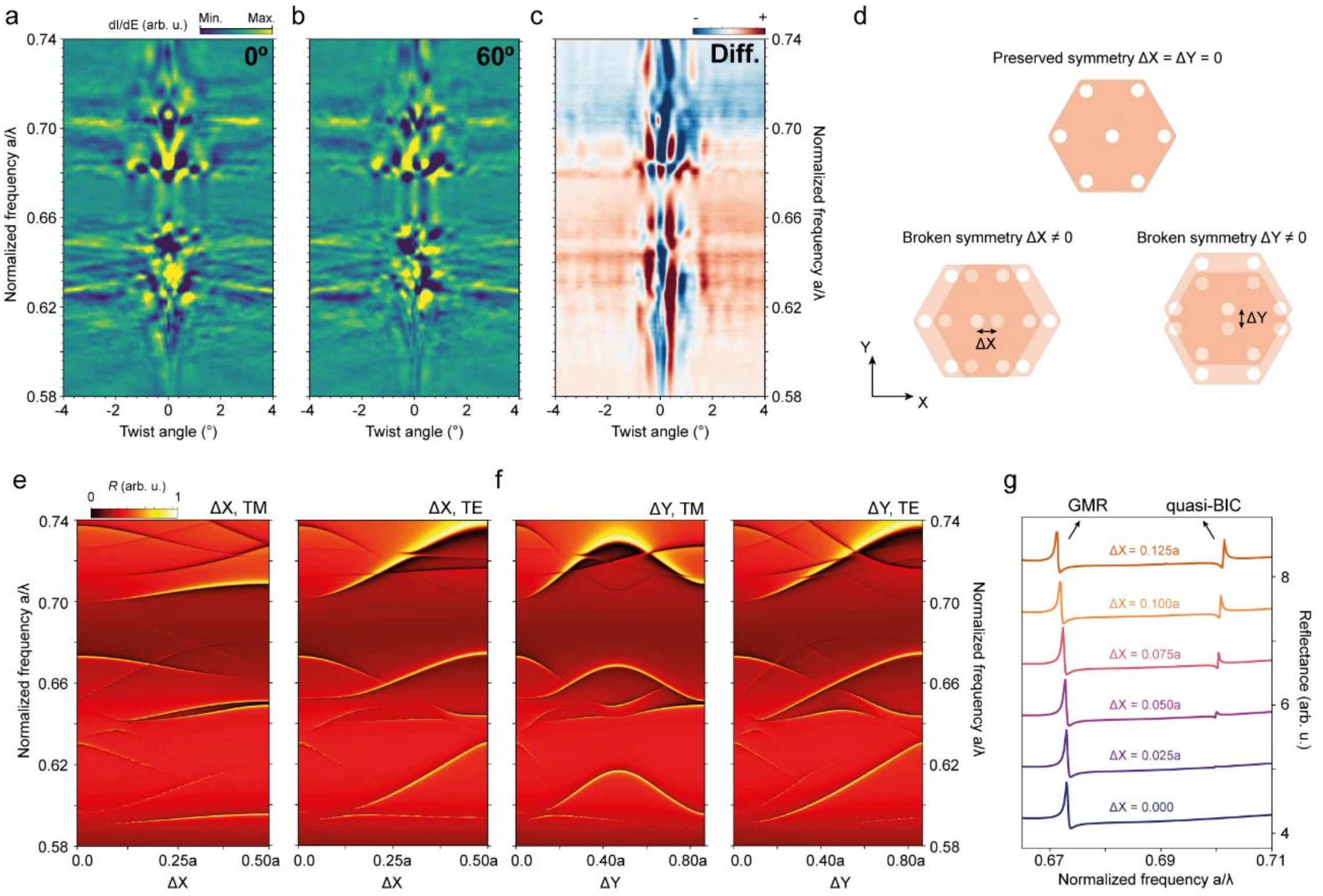

***Figure 5. Quasi-BIC response near rotational alignment driven by interlayer registry.*** *(a,b) Frequency-twist angle maps around two successive rotational alignments separated by 60°. Although the larger-angle resonance landscape is reproduced, the fine structure within approximately 1° of alignment differs between the two configurations. (c) Difference map between (a) and (b), highlighting the alignment-localized variation of the optical response. (d) Schematic of symmetry-preserving and symmetry-breaking configurations for the interlayer stacking registry. (e,f) Calculated reflectance for the aligned PhC bilayer*

*as a function of lateral displacement along the two in-plane directions, $\Delta X$ and $\Delta Y$, for TM (left) and TE modes (right). (g) Evolution of two representative TM resonances with increasing horizontal displacement. A Fano-like quasi-BIC resonance near $a/\lambda = 0.70$ becomes optically visible as $\Delta X$ increases, whereas the guided mode resonance (GMR) near $a/\lambda = 0.675$ primarily shifts in frequency while its linewidth remains nearly unchanged.*

To test this interpretation, we perform rigorous coupled-wave analysis (RCWA) calculations for the aligned bilayer while varying its relative lateral displacement ($\Delta X$, $\Delta Y$). **Figures 5e, f** show the calculated reflectance of TE and TM modes for displacements along the X (**Fig. 5e**) and Y (**Fig. 5f**) axes, over the experimental frequency range. Since the calculations are performed at normal incidence, we note that TE modes are associated with an incident electric field polarized along the X axis, and TM modes with polarization along the Y axis.

Here, several resonances acquire substantial optical contrast only at finite lateral displacement, suggesting a transition from a dark BIC to a radiative quasi-BIC upon registry-driven symmetry breaking. We note that, although the dielectric asymmetry of the experiment weakly lifts the symmetry protection (see **SI**), our calculations show that the interlayer registry strongly modulates the radiative coupling of the aligned PhC bilayer.

**Figure 5g** compares the evolution of two representative TM resonances with increasing lateral displacement along X. Near $a/\lambda = 0.70$, a Fano-like resonance becomes optically visible as $\Delta X$ increases, consistent with the activation of a quasi-BIC mode. In contrast, the resonance near $a/\lambda = 0.675$, associated with a conventional guided mode, primarily shifts in frequency with increasing $\Delta X$, while its linewidth remains nearly unchanged. These contrasting behaviors support the assignment of the low-angle response to registry-sensitive quasi-BIC resonances.

# Conclusions and outlook

In summary, we have demonstrated continuous twist spectroscopy of reconfigurable moiré photonic structures. By combining continuous twist control with *in situ* optical characterization, our measurements provide a continuous view of how the response of a twisted PhC bilayer evolves across the full angular range. A semianalytical momentum-folding model establishes the reciprocal-space origin of the measured resonances and distinguishes contributions from different moiré momentum-transfer shells. Near rotational alignment ($|\theta| < 1°$), we observe a pronounced registry-dependent optical response, consistent with quasi-BIC activation.

The platform therefore provides a modular route to explore moiré nanophotonics, where the twist-dependent response of a given PhC bilayer can first be mapped continuously, and the bilayer subsequently fixed at the desired twist configuration. This integrated characterization-and-assembly workflow could streamline the fabrication of moiré photonic devices. More broadly, our approach natively enables integration with van der Waals materials and active or nonlinear media (*13*, *23*, *24*, *54–59*), as well as with the assembly of novel moiré photonic structures like heterobilayers and multilayers (*60*, *61*). The ability to rotate the PhC slabs in direct contact also opens a route to explore moiré photonics in the strong interlayer-coupling regime (*62*, *63*). Ultimately, our results establish continuous twist control as a practical experimental handle, bridging the gap between static proof-of-concept structures and fully reconfigurable photonic matter.

# Materials and methods

## Device Fabrication

The $SiN_x$ membranes, conventionally used as TEM grids, are purchased from Ted Pella Inc. The refractive index for $SiN_x$ is $n \approx 2.02$ at 650 nm. We specifically use the product #21585-10, with a nominal lattice pitch of 400 nm, and hole radius of 50 nm. Even though the nominal thickness of these samples is 200 nm, we experimentally find that the sample thickness is closer to 300 nm.

The $SiN_x$ holey membranes are picked up using nail polish (*33*) transfer and stacked onto a $Si/SiO_2$ chip (290 nm oxide thickness). The pickup and transfer are performed at temperatures of T = 60°C and T = 110°C, respectively. After transfer, samples are cleaned in subsequent acetone and isopropanol baths. The $SiN_x$ membranes are cut mechanically using an AFM tip micro-plowing technique (*34*) and are then picked up using a PVC-coated PDMS dome (*64*).

PVC stamps are prepared following the methods detailed in Ref. (*64*) . A PVC food wrap from Riken Technos is used as the pick-up polymer. PDMS pyramids are prepared from liquid PDMS (Sylgaard 184) in a ratio of 1:10 on top of a square PDMS piece (Gel-Film PF 4 × 17.0 mil by Gel-Pack). To create a high-aspect ratio pyramid, three drops of liquid PDMS are sequentially placed on top of each other using wires of decreasing diameter. Each drop is cured on a hot plate (110°C) before the next one. The PVC film is placed on top of the PDMS pyramid using double-sided tape and has to be thoroughly cleaned with isopropanol to remove plasticizers before flake pick-up. A test touch on a clean Si chip area can help evaluate polymer cleanliness.

## Optical setup

The optical setup is based on a commercial metallurgical microscope (e.g., Motic BA310) modified with a customized trinocular port, as described in previous work (*35*). To enable micro-reflectance and transmittance measurements, a 90:10 beam splitter is integrated into the trinocular path: 10% of the light is directed to a CMOS camera for sample imaging, while the remaining 90% is coupled into a multimode optical fiber placed at the image plane. The fiber core acts as a confocal pinhole, restricting light collection to a region whose size is set by the projected fiber-core diameter. The fiber is connected to a white-light source for initial alignment and subsequently to a CCD spectrometer for signal acquisition.

Our microscope turret has the following refractive objectives:

20× Motic, NA = 0.40, $\phi$ = 23.58°;

10× Motic, NA = 0.22, $\phi$ = 12.71°;

5× Motic, NA = 0.13, $\phi$ = 7.47°.

The following optical fibers were used in this study:

Fiber 1 - Thorlabs Multimode Fiber M28L02, 400 µm core diameter, NA = 0.39

Fiber 2 - Thorlabs Multimode Fiber M15L01, 105 µm core diameter, NA = 0.22

The fiber core diameter determines both the spot size for signal collection and the effective NA of the joint optical system. To maximize the optical signal, we ensure that the fiber’s NA always matches or exceeds the NA of the objective. Unless specified otherwise, all datasets were acquired using Fiber 1. For the 5× objective, we swap to Fiber 2 (whose NA is still larger than 0.13) to maintain a collection-spot diameter below 20 µm.

Three different fiber-coupled spectrometers were used in this study: CCS20 spectrometer from Thorlabs, with low spectral resolution (< 2 nm @ 633 nm) but large spectral range (200-1000 nm); CCS175 spectrometer from Thorlabs, which provides medium spectral resolution (< 0.6 nm @ 633 nm) and medium spectral range (500-1000 nm) and MayaPro2000 spectrometer from OceanOptics, which offers high spectral resolution (< 0.2 nm @ 633 nm) with lower spectral range (279-738 nm)

All the data shown in the Main Text were acquired using the MayaPro2000.

### Device Morphology

The slab’s dimensions and morphology were studied using atomic force microscopy (AFM) and scanning electron microscopy (SEM). AFM measurements were performed in a Nanotec AFM system in dynamic mode under ambient conditions, using PPP-FMR silicon cantilevers (Nanosensors) with a nominal force constant and resonance frequency of $3\ \mathrm{N\ m^{-1}}$ and 75 kHz, respectively. Gwyddion software (*65*) was used to analyze the images. SEM measurements were performed using a Apreo ChemiSEM S HiVac system (Thermo Fisher). Secondary electrons were detected using the Everhart-Thornley Detector mode, with typical working distances between 3-10 mm.

### Use of AI language models

Large language models (LLM) have been used to improve the English grammar and writing style of this manuscript, as well as generating Python code for experiment control and data analysis. The authors have reviewed, edited, and revised any LLM-generated content and take ultimate responsibility for the content of this publication. This work builds on publicly available codes (MPB, grcwa/RCWA, and the extended RCWA implementation) (see References). All modifications and adaptations were carried out by the authors using Anthropic's Claude Code as an AI coding assistant within VS Code.

## Data, code, and materials availability:

All the data and code required to reproduce the findings presented in the Main Text are available at the following online repository:

https://zenodo.org/communities/2dfoundry

## Acknowledgments

We thank Julia Hernández-Ruiz and Carmen Munuera for performing the topographic measurements of the samples. We thank Ismael Ballesteros for his assistance in the SEM measurements. **Funding:** R.L.M. acknowledges funding from the European Union’s Horizon Europe research and innovation programme under the Marie Skłodowska-Curie grant agreement No. 101206858. We acknowledge funding from PREP2023-001999 and PID2023-151946OB-I00 (funded by MICIU/AEI/10.13039/501100011033, and from ERDF/EU). J.J.A-S. acknowledges support from an INPhINIT Retaining Fellowship from "La Caixa" Foundation (ID 100010434) with code LCF/BQ/DR24/12080025, and a postgraduate fellowship at Residencia de Estudiantes funded by the Madrid City Council. A.B. acknowledges funding by the Ministry of Science and Innovation (Spain) through Project PID2024-158675OB-C21. A.M. acknowledges support from Grant PID2022-137569NB-C42 funded by MCIN/AEI/10.13039/501100011033 and by ERDF/EU, and Grant EIC24-1-17304 from the Programa Fundamentos FBBVA. A.C.-G. acknowledges funding by the Ministry of Science and Innovation (Spain) through the project PID2023-151946OB-I00 and the European Research Council through the ERC-2024-SyG SKIN2DTRONICS. ICMM-CSIC authors also acknowledge support from the Severo Ochoa Centres of Excellence program through Grant CEX2024-001445-S, funded by MICIU/AEI/10.13039/501100011033.

## Author contributions:

R.L.M. led sample fabrication, experimental measurements and data curation. N.G. and T.P. supported sample fabrication and experimental measurements. A.B., J.J.A.-S., J.R.D.-R. and A.M. performed the theoretical modeling. R.L.M., A.B. and A.C.-G. contributed to the conceptualization of the project and data curation. A.C.-G. led funding acquisition, project administration, resources, project supervision and supported the methodology. R.L.M. and A.C.-G. wrote the manuscript with input from all co-authors. All authors have given approval to the final version of the manuscript.

## Competing interests:

The authors declare no competing financial interests.

# Supporting Information

## This PDF file includes:

Supporting Text

Figs. S1 to S19

Tables S1 and S2

References (*64-68*)

## Supporting Videos S1-S5

# Continuous twist engineering of moiré photonic bilayers

*Rafael Luque Merino[1,*], Nicolò Galizia[1], Juan J. Alvarez-Serrano[2], Thomas Pucher[1], Juan Ramón Deop-Ruano[2], Alejandro Manjavacas[2], Álvaro Blanco[1,*] and Andres Castellanos-Gomez[1,*]*

*[1]Instituto de Ciencia de Materiales de Madrid (ICMM-CSIC), Madrid, E28049, Spain*

*[2]Instituto de Química Física Blas Cabrera (IQF), CSIC, 28006 Madrid, Spain*

rafael.luque@csic.es

a.blanco@csic.es

andres.castellanos@csic.es

## Table of contents

# S1. Eccentricity correction for bottom PhC

## S1.1. Protocol for eccentricity correction

To align the sample with the rotator’s rotational axis, we use the following iterative procedure: **Initial Centering:** Place the target on the substrate stage and image it under low magnification. Rotate the stage slightly to observe the sample’s trajectory. The sample will trace an elliptical path, allowing us to visually estimate the axis of rotation. **Adjustment:** Using the secondary (fine) XY positioners, shift the sample toward the estimated center of rotation. If the sample moves out of the field of view during this process, use the coarse XY positioners to re-center it. Coarse adjustments do not alter the sample's position relative to the rotation axis. **Refinement:** Repeat this process, gradually increasing the magnification as the sample's path becomes more concentric with the rotation axis. **Fine Tuning:** Once at high magnification (e.g., 20×), align the region of interest with the optical fiber collection spot. Rotate the stage 180° and mark the initial and final positions of the sample. Adjust the sample to the midpoint between these two positions using the fine XY positioners. Finally, use the coarse positioners to re-align the sample with the collection spot. To quantify the alignment precision relative to the true rotation center of the stage (Fig. S1), we use a custom Python framework to track the displacement of a target point during a full 360° rotation. The analysis is performed by extracting frames from a video that records a complete rotation of the stage. The sample was previously placed in close proximity to the stage’s rotational axis, following the aforementioned protocol.

This cycle is repeated until the displacement of the sample is negligible during rotation.

## S1.2. Benchmarking the eccentricity correction

In the initial frame, a local coordinate system is established by defining a set of N reference anchor points ($A_i$). These anchors, positioned on high-contrast structural features of the sample, serve as primary fiducial markers. We also define here the target points ($T_j$) to track.

The coordinates of the anchors are manually tracked at discrete, regular frame intervals. The anchor coordinates for all intermediate frames are then derived via 1D linear interpolation, yielding reference trajectories across the entire angular domain. These interpolated paths serve as a baseline to reconstruct the global rotation matrix.

For each experimental frame t, the framework computes an optimized partial affine transformation matrix, $M(t) \in \mathbb{R}2 \times 3$. This matrix maps the initial manual anchor coordinate set $A_i(0)$ to their interpolated temporal positions $A_i(t)$ by minimizing the mean squared error. To rigorously preserve the geometric integrity of the rigid body, the framework restricts the spatial degrees of freedom exclusively to translation ($\Delta x$, $\Delta y$), rotation ($\theta$), and isotropic scaling (s) of the points.

Once derived, the global rotation matrix is applied to the initial position vectors of the target points $T_j(0)$. This mathematical projection linearly transforms the targets into the current frame $T_j(t)$.

Finally, the resulting sub-pixel tracking coordinates are converted into the physical domain via a calibration factor, $C_{scale}$. For each target $T_j$, the framework extracts the relative inter-frame spatial displacements from the original position $(\Delta x, \Delta y)$ and calculates the absolute displacement magnitude, defined by the Euclidean norm $\Delta D_{abs} = \sqrt{\Delta x^2 + \Delta y^2}$ (see Fig. S1).

To quantitatively verify the sample-centering accuracy, a benchmark test was performed on a lithographically defined metallic cross on a $Si/SiO_2$ substrate. The cross has been previously adjusted to reduce eccentricity as described above. In Fig. S1, we depict the absolute displacement of the cross’ center over a 360° continuous rotation. The absolute displacement of the cross' center remains below 2 µm across the first 150° and then increases up to 7 µm at larger angles. Since commercial compact motorized rotation stages typically specify µm-scale eccentricity/runout, the maximum residual displacement below 7 µm indicates that the optical correction brings the experiment close to the mechanical limit of the rotation platform rather than being limited by poor sample centering. One can obtain the full rotational information in smaller twist ranges, as prescribed by the symmetries of the studied samples ($C_6$ in this experiment).

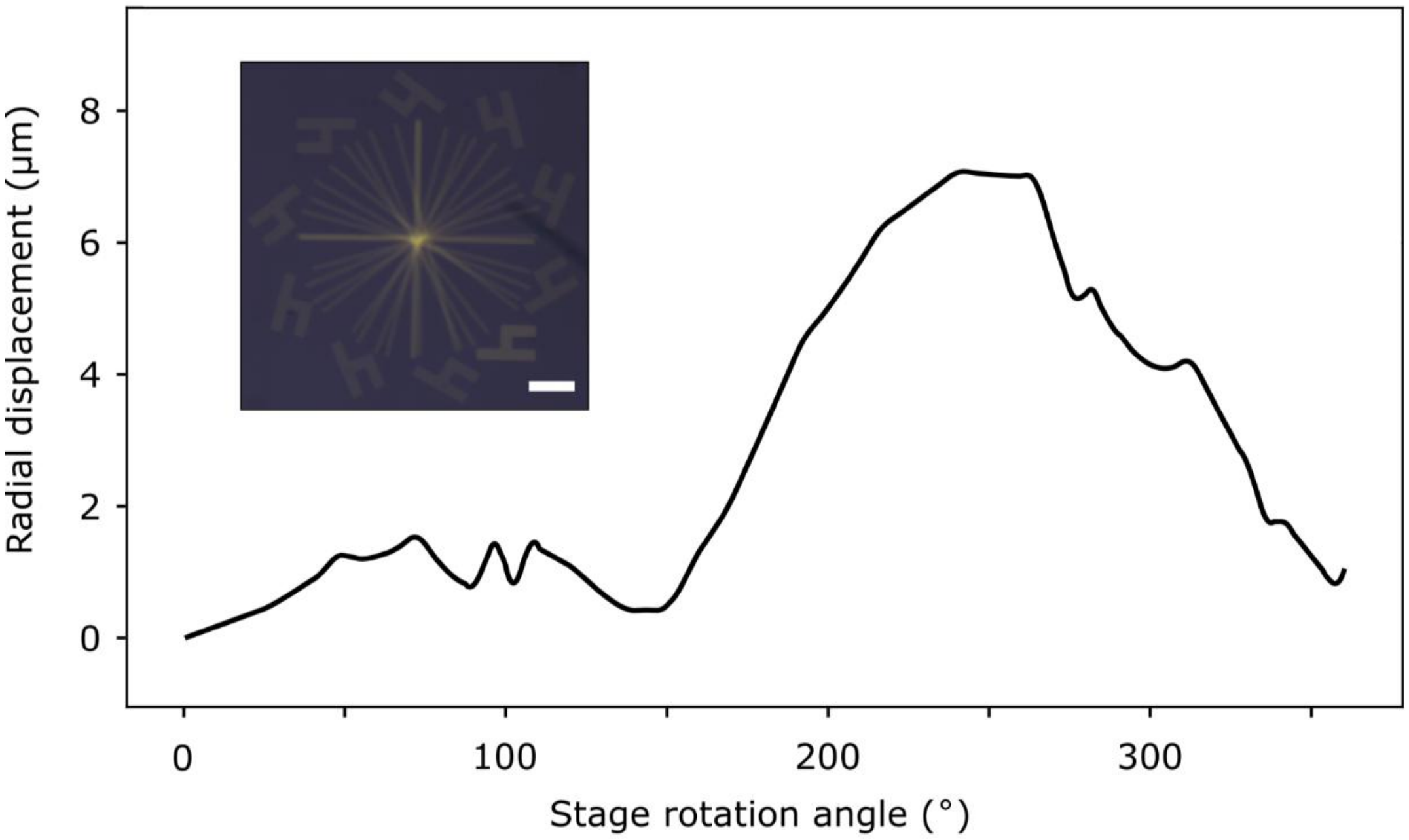

***Fig. S1. Cross center tracking over a full rotation***. *Tracking result of the sample centering accuracy. Absolute displacement of the cross center measured over a complete 360° rotation. The continuous tracking reveals a highly stable alignment, with the center displacement never exceeding $\Delta D_{abs} < 7$ µm. Inset:*

*composite optical micrograph of cross rotation generated by overlaying individual frames. Scale bar corresponds to 30 µm.*

## S2. Automated moiré pattern tracking

The spatial evolution of the moiré lattice period $L_M$ as a function of the experimental twist angle $\theta$ is quantified through a computational framework developed in Python. In the initial frame, we define a square region of interest (ROI) within the twisted PhC interface (Fig. S2). All subsequent analysis is performed in this ROI.

To resolve structural modulations under low-contrast conditions, the extracted ROI undergoes a spatial preprocessing pipeline designed to optimize local contrast, eliminate uneven background illumination, and suppress high-frequency experimental noise. The pre-processed matrix is then transformed into the frequency domain via a 2D Fast Fourier Transform (FFT).

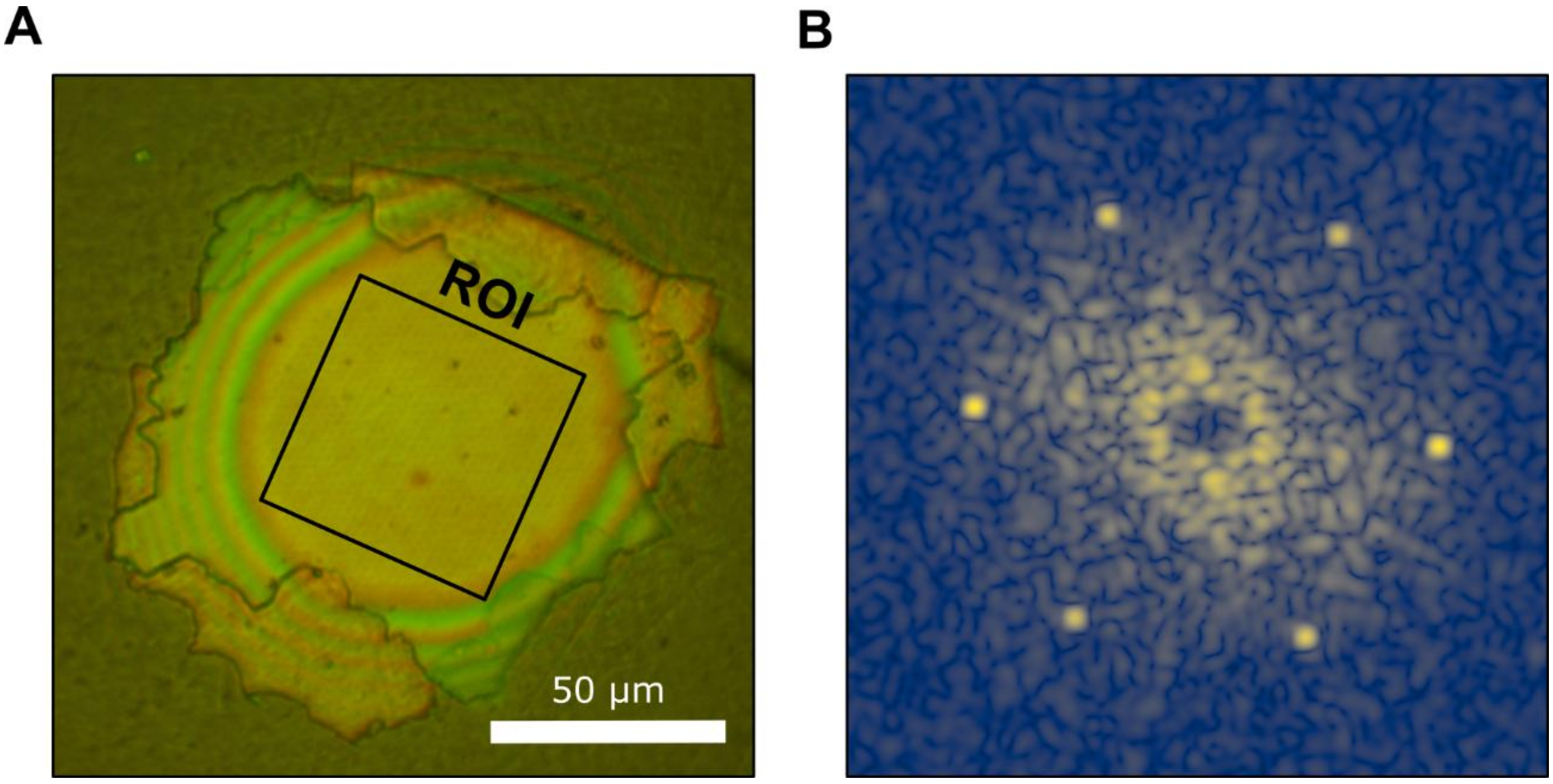

***Fig. S2. ROI Selection and FFT extraction.*** *A) Optical image of the interface between the two photonic crystals. The black square indicates the ROI selected for the analysis. B) Corresponding two-dimensional FFT performed on the ROI.*

To achieve high precision spectral interpolation and enable sub-pixel localization, the matrix is zero-padded by a factor of 16, significantly enhancing the discrete spectral resolution. Within the resulting 2D power spectrum, logarithmic compression, smoothing, and contrast tuning are applied to prevent intense central features from obscuring the faint peripheral frequencies stemming from the moiré superlattice.

This enhanced 2D spectrum is azimuthally integrated into a 1D radial profile, which is lightly smoothed to eliminate micro-fluctuations and detrended to remove background slopes and flatten the baseline.

Moiré period tracking across frames operates by extracting the two most prominent spectral peaks from the FFT radial profile, ranked by their Signal-to-Noise Ratio (SNR) relative to the local background (Fig. S3). For each angular step, the radius of each candidate FFT peak is converted into the primitive moiré lattice period of the triangular lattice. Because the FFT peak radius determines the reciprocal-lattice-plane spacing rather than the primitive lattice constant directly, the extracted period is multiplied by the geometric factor $2/\sqrt{3}$. The resulting values are evaluated against the theoretical moiré period calculated from the individual-layer lattice constant and twist angle, and the candidate exhibiting the minimum absolute deviation from the theoretical prediction is selected.

During the processing of the extracted period data, two physical acceptance limits for the moiré period length are defined based on the geometric and optical characteristics of the setup. First, the physical upper boundary of the period is limited by the geometry of the region of interest (ROI). Recognizing a periodic pattern generally requires a minimum of two complete moiré periods within the ROI, restricting the maximum measurable period to half the length of the ROI dimension (Fig. S2A). Second, using standard optical parameters (NA = 0.40, $\lambda$ = 550 nm), the physical lower boundary of the period is calculated by the theoretical Rayleigh resolution limit and multiplied by a factor of 2.0 to guarantee sufficient fringe visibility. Both acceptance limits are applied to the corrected primitive moiré lattice period $L_M$, after conversion from the FFT-derived lattice-plane spacing by a factor $2/\sqrt{3}$.

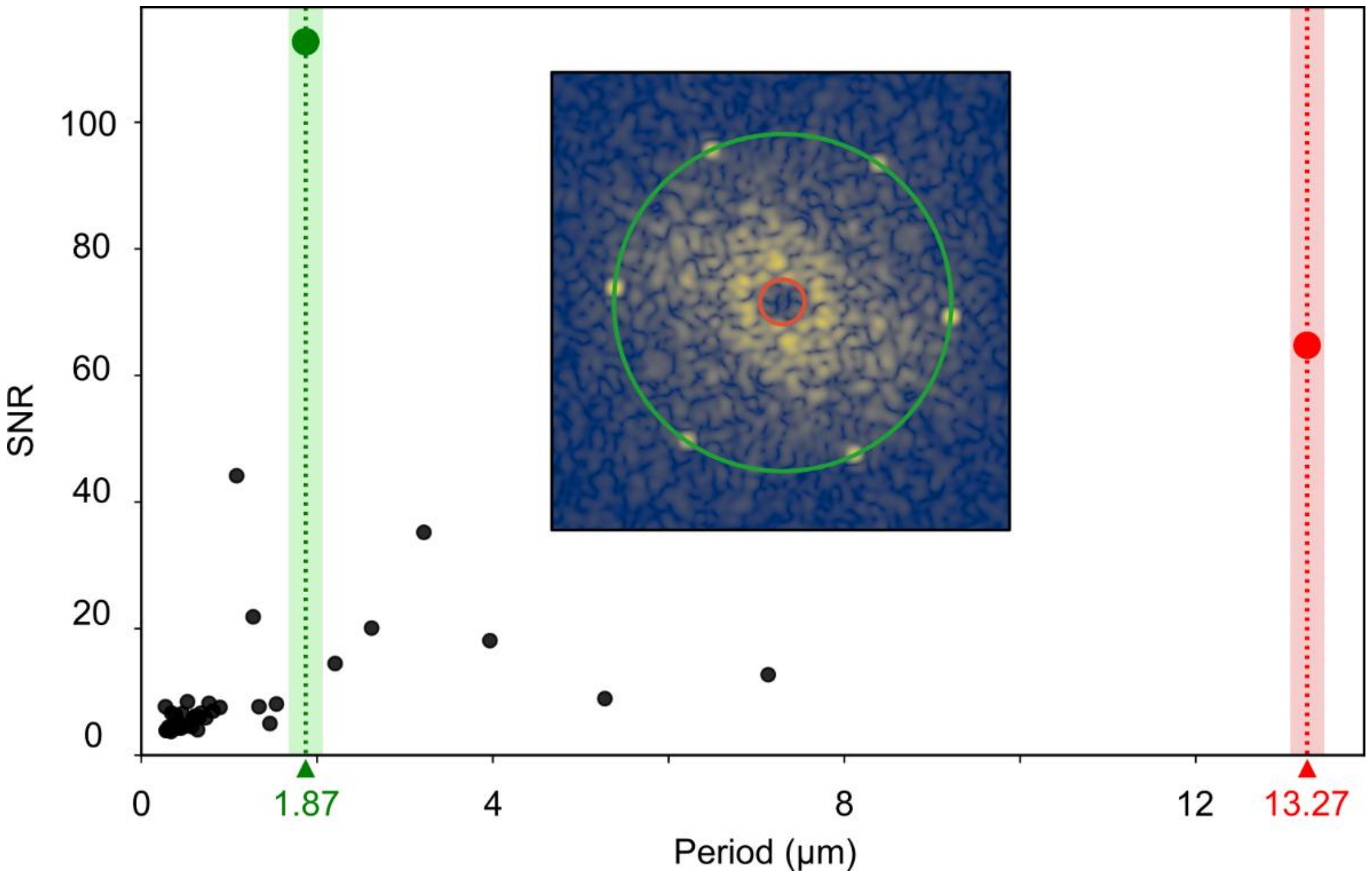

***Fig. S3. Extraction of moiré period.*** *SNR values of the FFT frequency spectrum plotted as a function of the inferred triangular-lattice moiré period. The tracking algorithm isolates the two most prominent spectral peaks, indicated in green (primary peak with maximum SNR) and red (secondary peak). Inset: Corresponding 2D-FFT power spectrum with overlaid rings matching the extracted peak radii.*

Final period values are extracted via the relationship $L_{\mathrm{raw}} = (N_{\mathrm{pad}} \cdot C_{\mathrm{cal}}) / r_0$, where the ratio $N_{\mathrm{pad}} / r_0$ converts the sub-pixel peak coordinate $r_0$ (pixels) into a spatial period in native pixels using the zero-padded matrix dimension $N_{\mathrm{pad}}$ (pixels), and $C_{\mathrm{cal}}$ is the objective calibration factor. For triangular systems, this raw perpendicular period $L_{\mathrm{raw}}$ is scaled by a geometric factor of $2/\sqrt{3}$ to yield the true moiré periodicity $L_M$. We compare the extracted moiré period with the theoretical expectation, given by the geometrical relation $L_M = \frac{a}{2sin(\theta_{eff}/2)}$, where $\theta_{eff}$ is the angular distance to the nearest 60° alignment and *a* is the lattice constant.

## S3. Fabrication workflow

To release the PhC slab from its original chip, the chip is heated to 60°C while in contact with the nail polish stamp and released in quick upward motion. To place the PhC slab on a $Si/SiO_2$ substrate, the stamp is brought in contact and the substrate is heated to 110°C for 1 min. Afterwards the stamp can be slowly lifted up, the nail polish detaches from the glass slide and is transferred to the substrate along with the PhC slab. A 5 min acetone bath dissolves the nail polish and after isopropanol rinsing and nitrogen blow-drying, the PhC slab has been successfully transferred to the $Si/SiO_2$ substrate.

To separate the whole PhC slab into small flake-like pieces, an AFM tip is used to micro-plow pieces from the full array. After dividing, selected pieces can be picked up with the PVC stamp. Pick-up is realized by going in contact at 70°C and slowly lifting up. Pick-up success can be increased by trying to lift only the edges of the PhC slab with the AFM tip directly after micro-plowing. Once picked-up the stamp with the PhC in combination with the PhC transferred previously onto the $Si/SiO_2$ substrate can be mounted in the experimental setup.

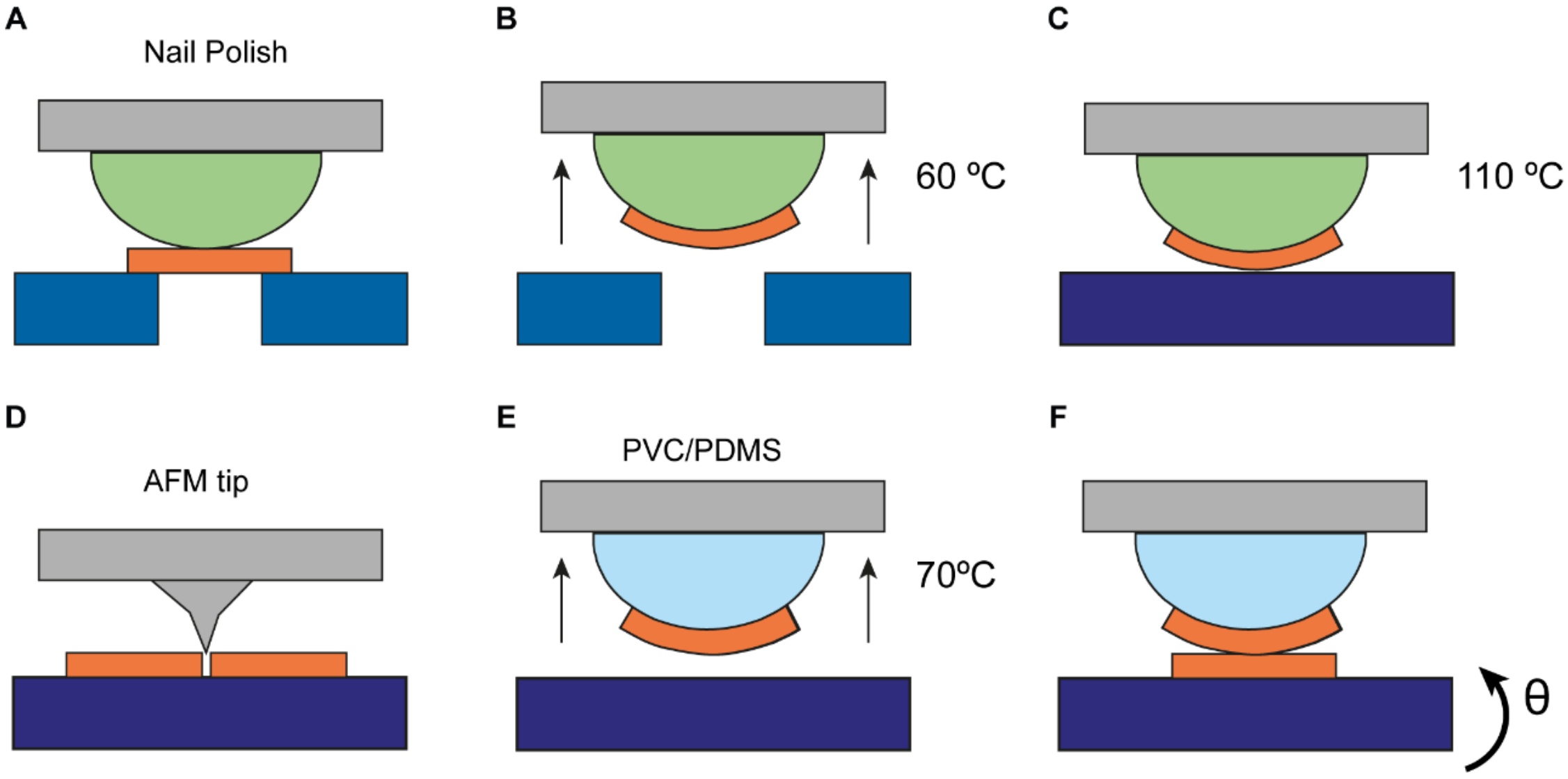

***Fig. S4. Workflow for fabrication of twisted PhC slabs.*** *A, B) Using a nail polish dome, the* $SiN_x$ *PhC is detached from its original chip. C) The* $SiN_x$ *PhC is transferred onto a* $Si/SiO_2$ *chip. The nail polish is melted at 110°C and then cleaned in acetone and isopropanol. D) With an AFM tip, we cut the PhC into two or more pieces using a micro-plowing technique. E) One of the PhC pieces is picked up using a PVC-covered PDMS dome at a temperature of 70°C. F) The bottom and top PhCs are brought into contact and the bottom one is rotated.*

# S4. Images of the fabrication workflow

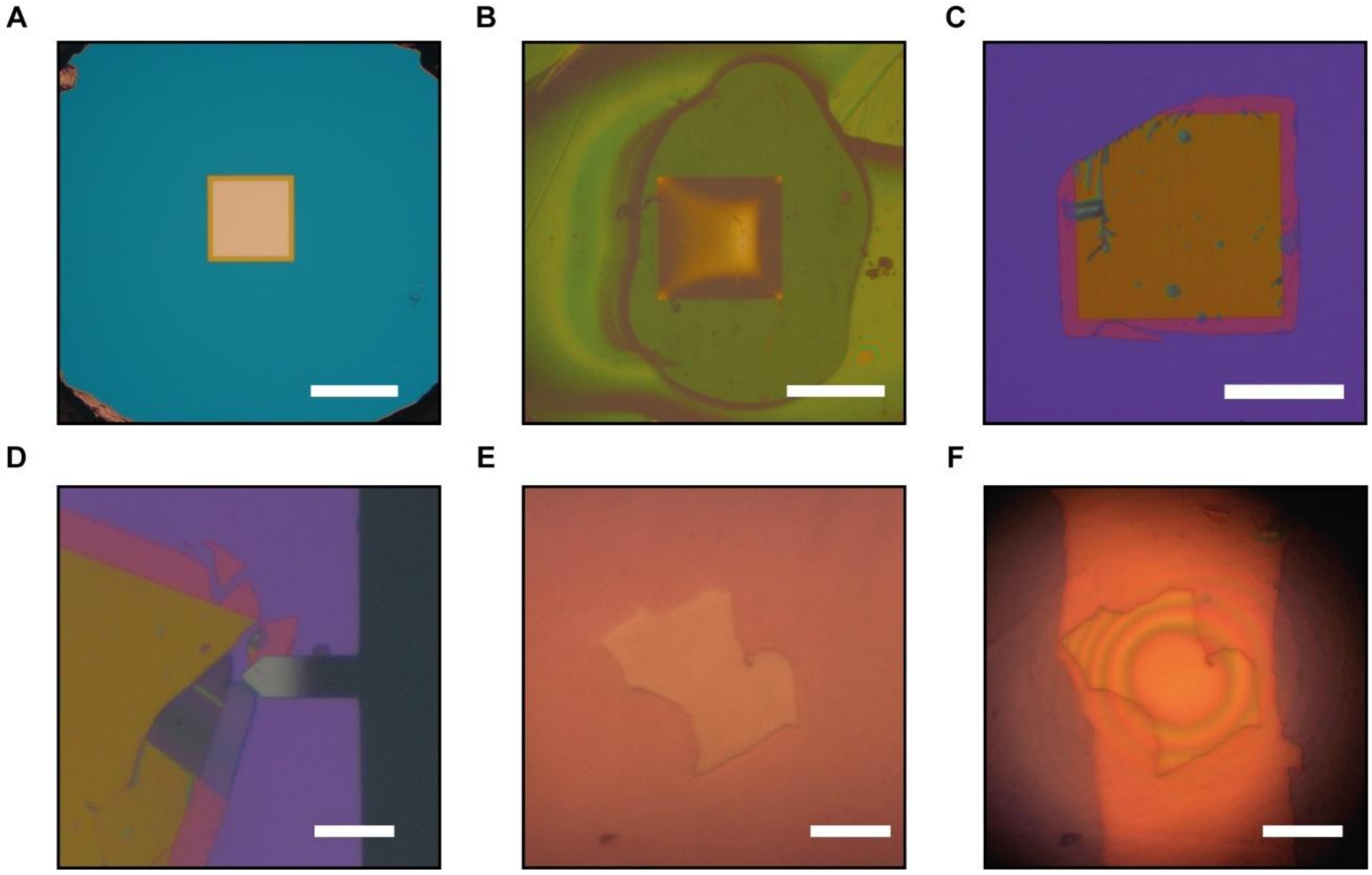

***Fig. S5. Images from fabrication workflow.*** *A) $SiN_x$ PhC in its original host chip, where the PhC is suspended. Scale bar corresponds to 500 µm. B) Picking up the PhC. The nail polish dome is in contact with the $SiN_x$ PhC, as the temperature is raised to 60°C. Scale bar corresponds to 400 µm. C) Transferred $SiN_x$ PhC onto a $Si/SiO_2$ chip. The pink outer edges of the membrane are composed by unpatterned $SiN_x$. Scale bar corresponds to 250 µm. D) Micro-plowing of the PhC using an AFM tip. Scale bar corresponds to 100 µm. E) Top PhC after PVC pickup. Scale bar corresponds to 25 µm. F) PhC bilayer in contact. Scale bar corresponds to 25 µm.*

# S5. SEM images of single and twisted $SiN_x$ PhC slabs

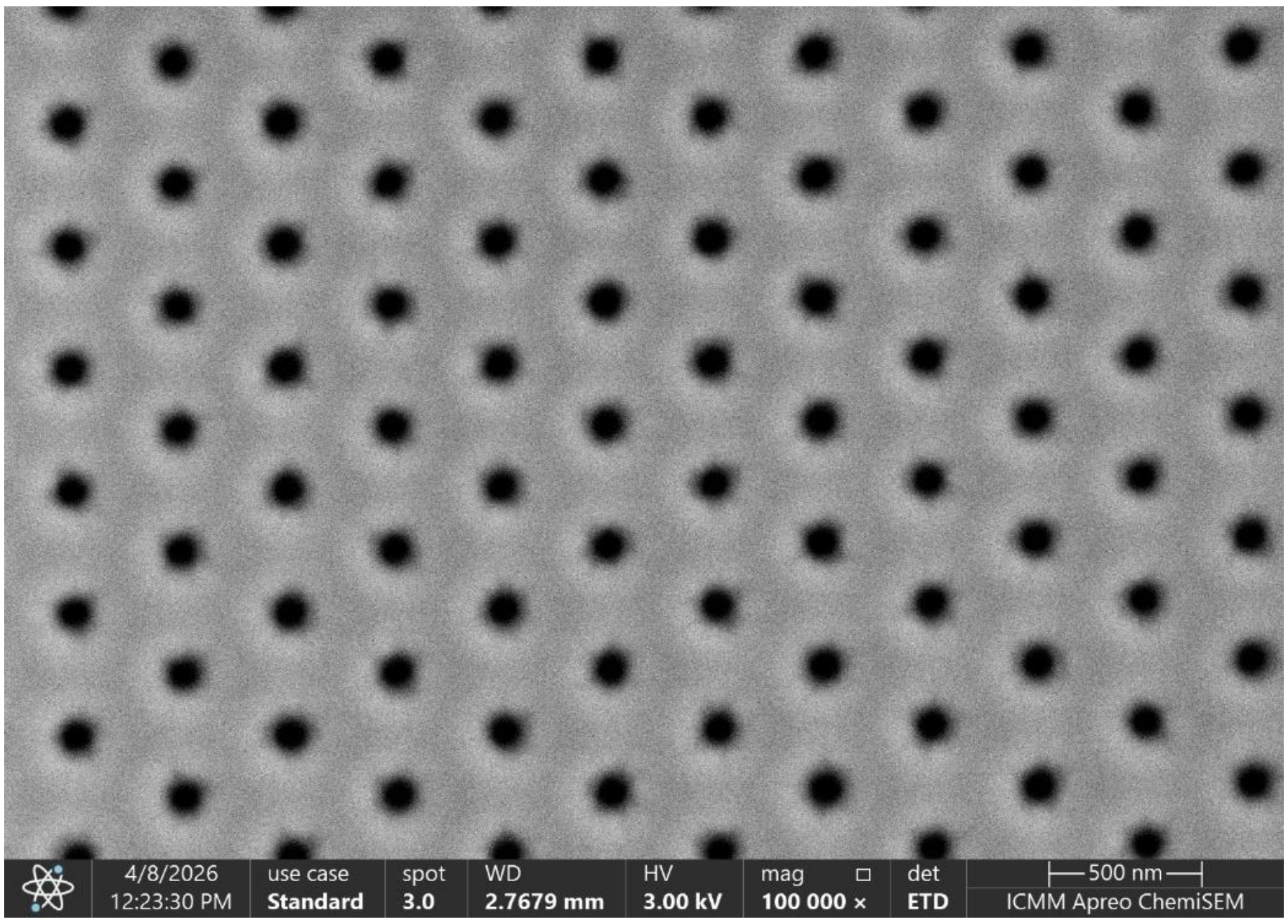

***Figure S6. Characterization of the PhC lattice.*** *Scanning electron micrograph of a $SiN_x$ PhC slab deposited on $Si/SiO_2$. The pitch and hole radius for this sample are $a = 400$ nm and $r = 50$ nm, respectively.*

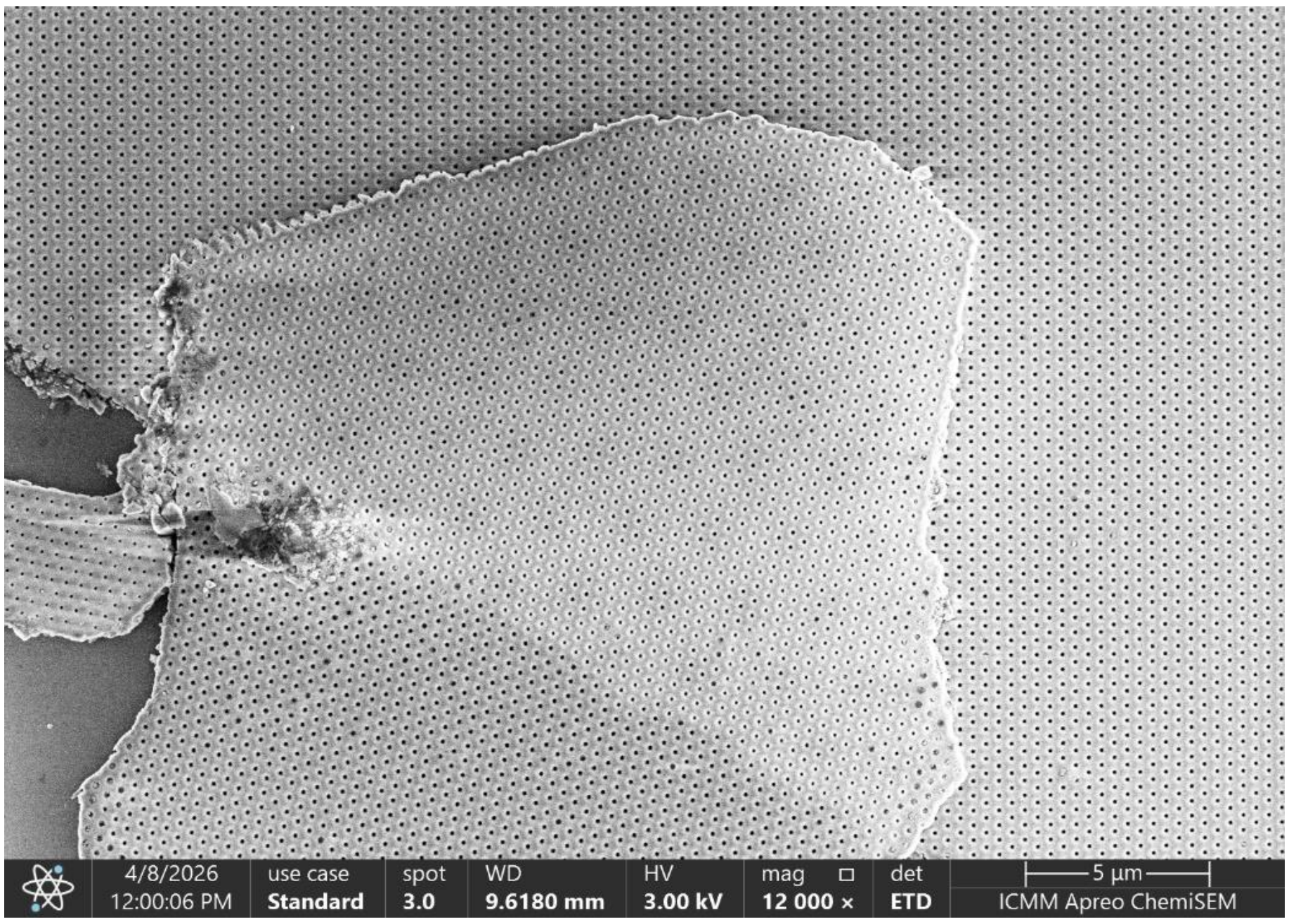

***Figure S7. Moiré superlattice between PhC slabs.*** *Scanning electron micrograph of two $SiN_x$ PhC slabs deposited on $Si/SiO_2$. The pitch and hole radius for both samples are $a = 400$ nm and $r = 50$ nm, respectively. In the overlap area, a dark moiré pattern with period $L_M \approx 1.81$ µm can be observed.*

# S6. Topographic characterization of the PhC slabs.

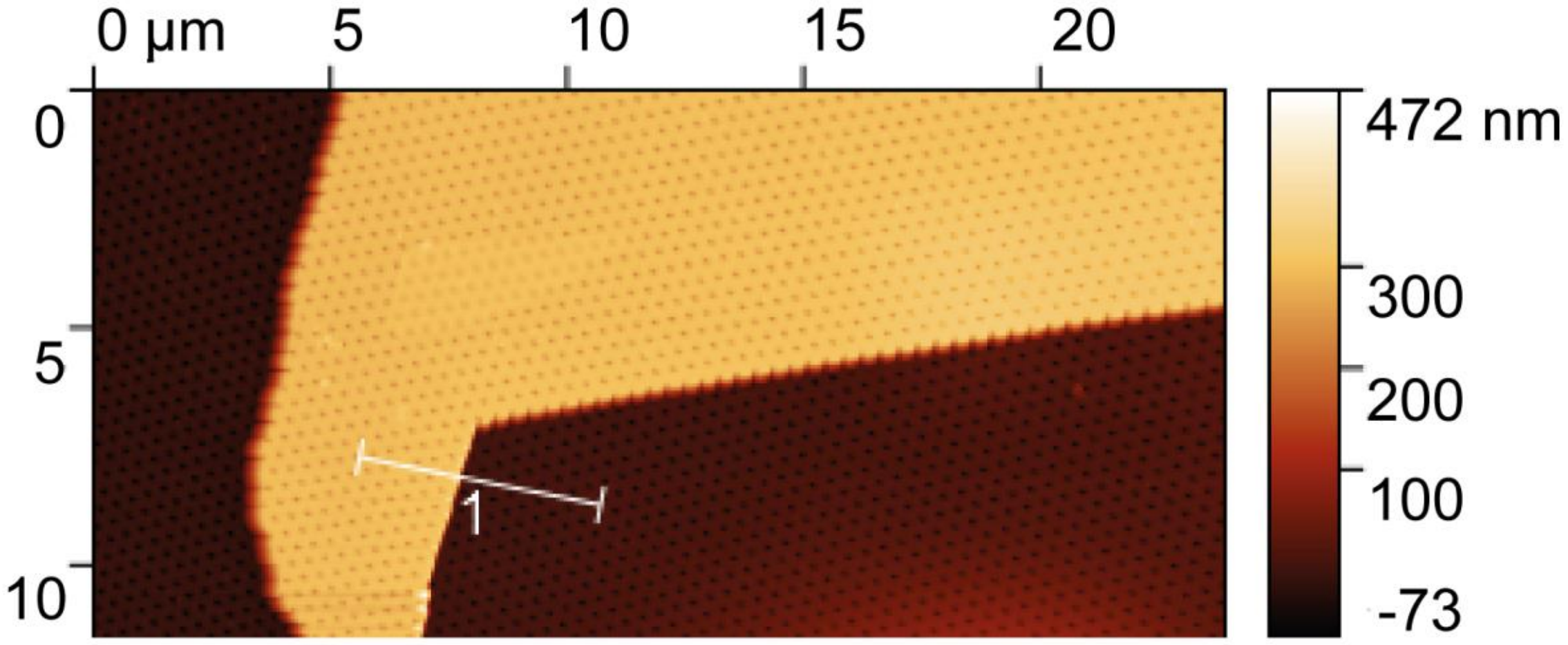

***Figure S8. Topographic map of the PhC slab.*** *Topography map of overlapping $SiN_x$ PhC slabs.*

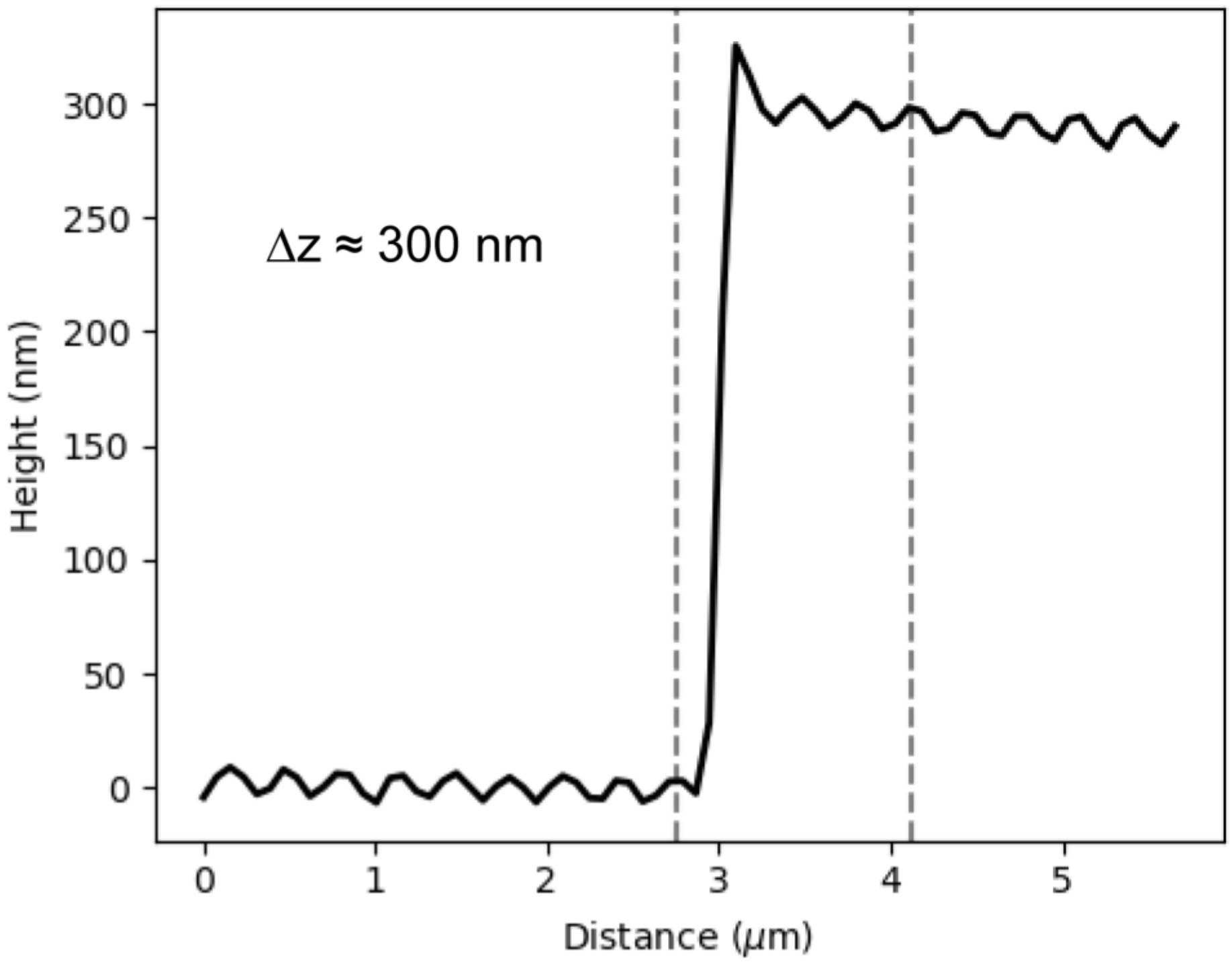

***Figure S9. Thickness of a single PhC slab.*** *Height profile of the sample across the white segment shown in Fig. S8. We find a slab thickness of $t \approx 300$ nm, which we use in all theoretical calculations.*

# S7. Setup images

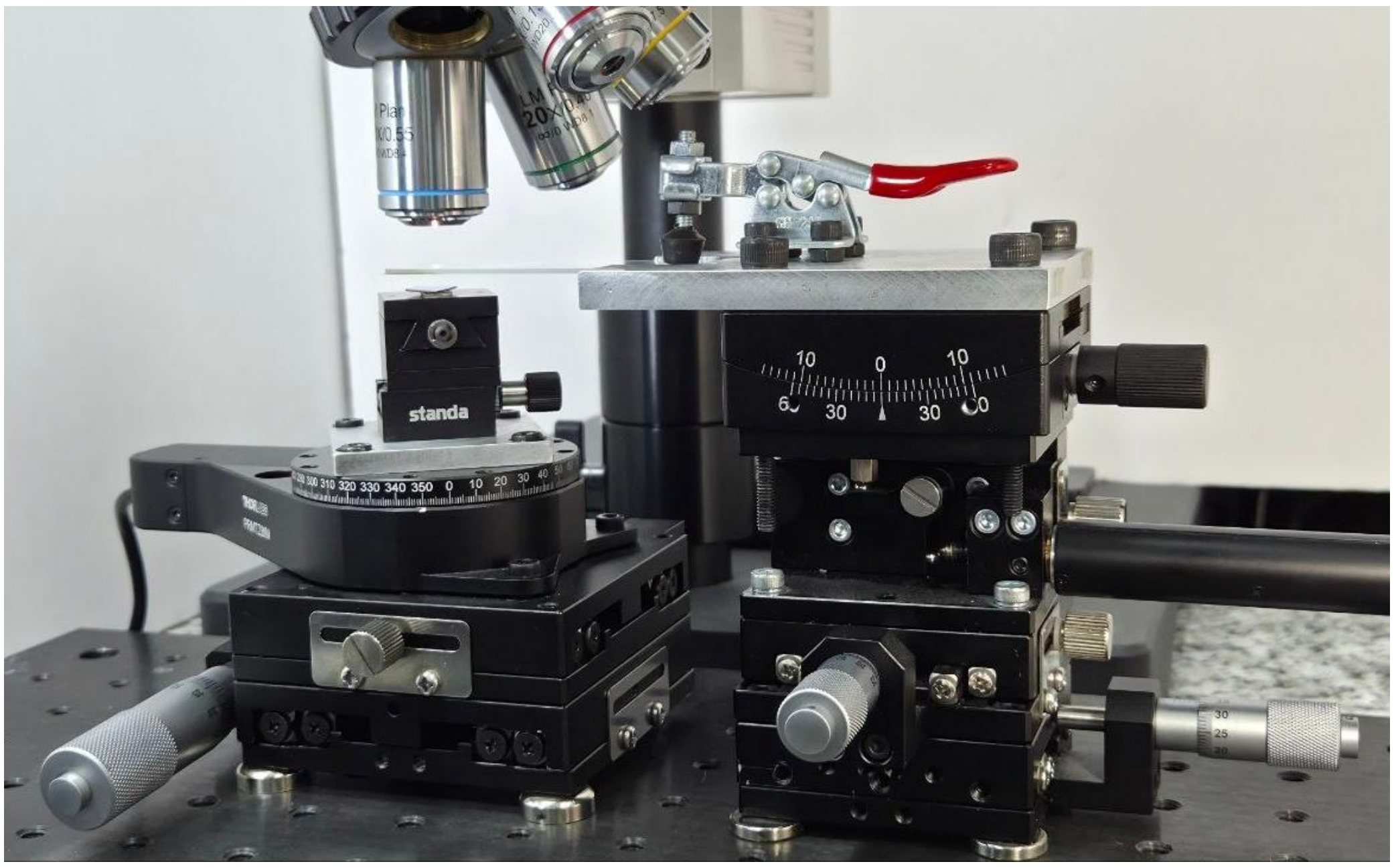

***Figure S10.*** *Experimental configuration used in this work. On the left, the eccentricity-corrected substrate stage featuring the coarse XY positioners, the electrically controlled rotation stage and the finer XY positioner. On the right side, the stamp stage with manual XY positioners, electrically controlled Z movement and a manual goniometer. The objective revolver is also pictured on the top.*

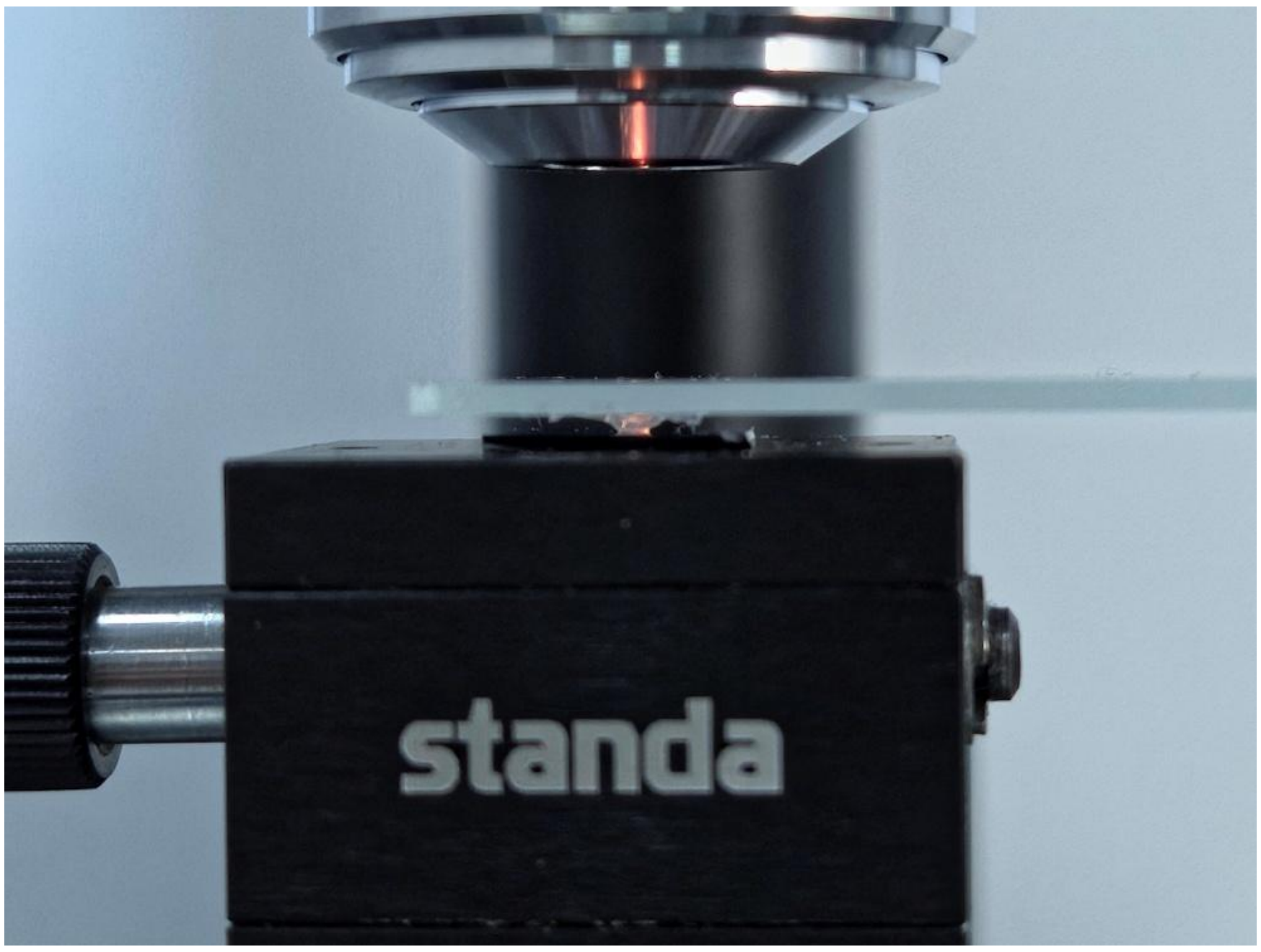

***Figure S11.*** *Close-up of the contact configuration between top and bottom PhC slabs.*

# S8. Frequency-twist angle maps across multiple rotations

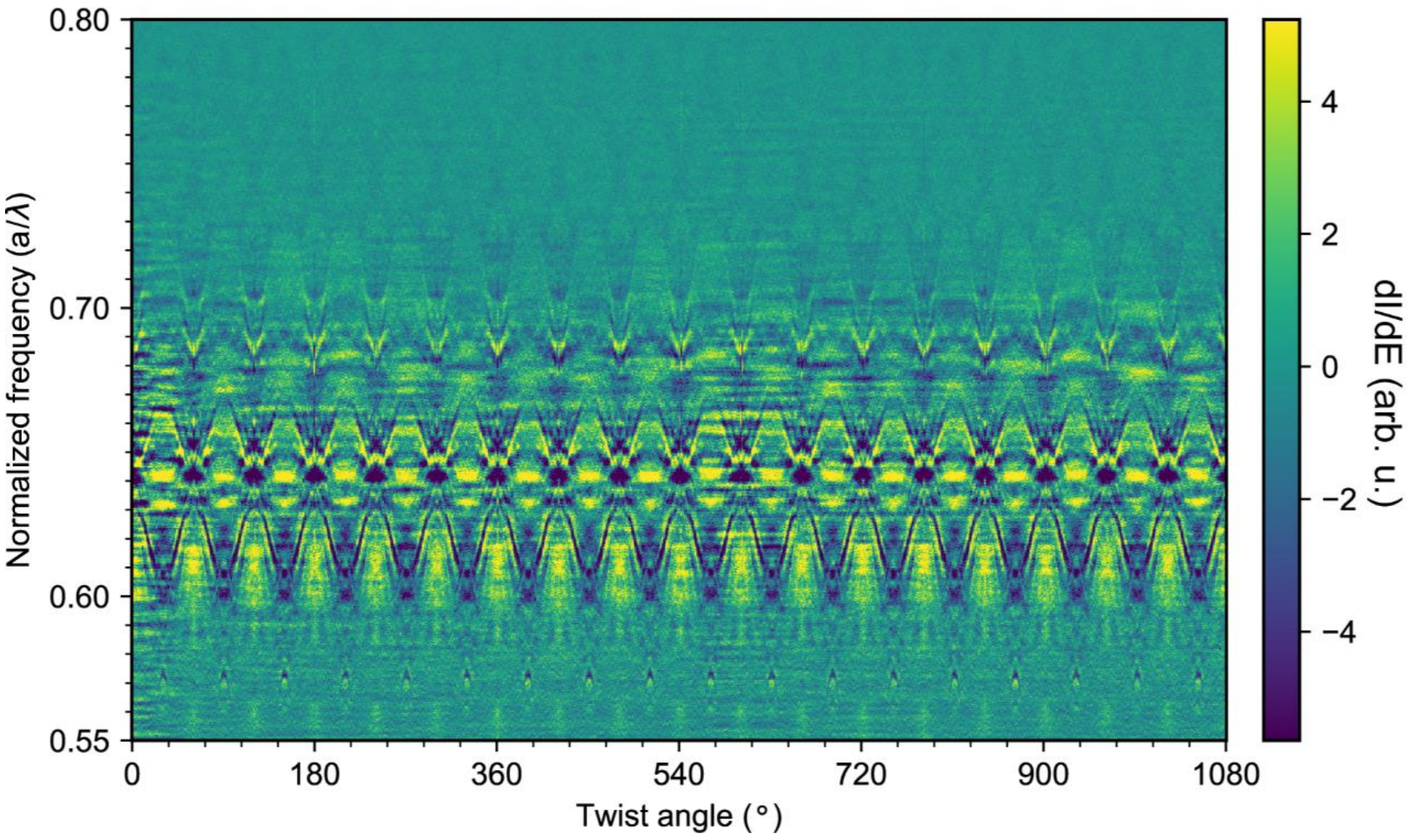

***Figure S12.*** *Spectral derivative (dI/dE) of the frequency-twist angle response for twisted PhC slabs across a continuous 1080° rotation. The main features discussed in the Main Text are remarkably robust over many rotation cycles. This dataset was acquired without any polarizer or analyzer, using the CCS175 spectrometer and Fiber 1.*

# S9. Frequency-twist angle maps for different polarization configurations

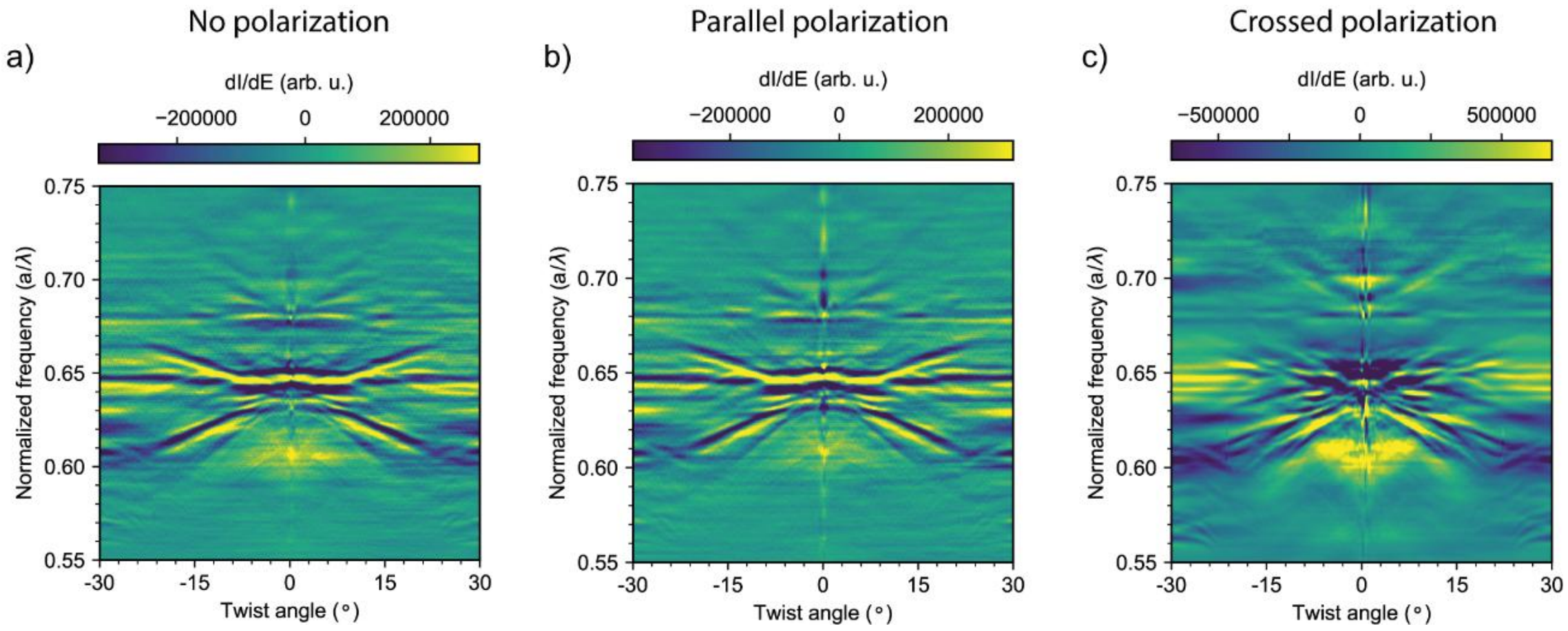

***Figure S13.*** *Spectral derivative (dI/dE) of the frequency-twist angle response for twisted PhC slabs under different polarization configurations. While the contrast is enhanced, the main features are visible for all the configurations. The three datasets were acquired using the 20× objective and Fiber 1.*

## S10. Effect of the system’s numerical aperture on the resonance visibility

The finite numerical aperture (NA) of the illumination introduces a distribution of incident in-plane momenta,

$$|\boldsymbol{k}_{inc}| \leq k_0 \mathrm{NA}$$

rather than a single normally incident wavevector. Each moiré scattering channel therefore samples a finite region around the nominal momentum $\boldsymbol{k}_{inc} + \boldsymbol{G}_{(i,j)}^{\theta}$. Increasing the effective numerical aperture broadens this momentum distribution and can enhance the experimental visibility of resonances that couple more efficiently at finite incidence angle. Conversely, reducing the aperture narrows the accessible momentum range and progressively suppresses several resonances observed at large twist angles. This behavior is illustrated in Figs. S14 and S15, where the visibility of the large-angle resonance manifold is shown to depend on the system’s NA, whether it is modified via the choice of refractive objective (Fig. S14) or by closing the microscope´s aperture diaphragm (Fig. S15).

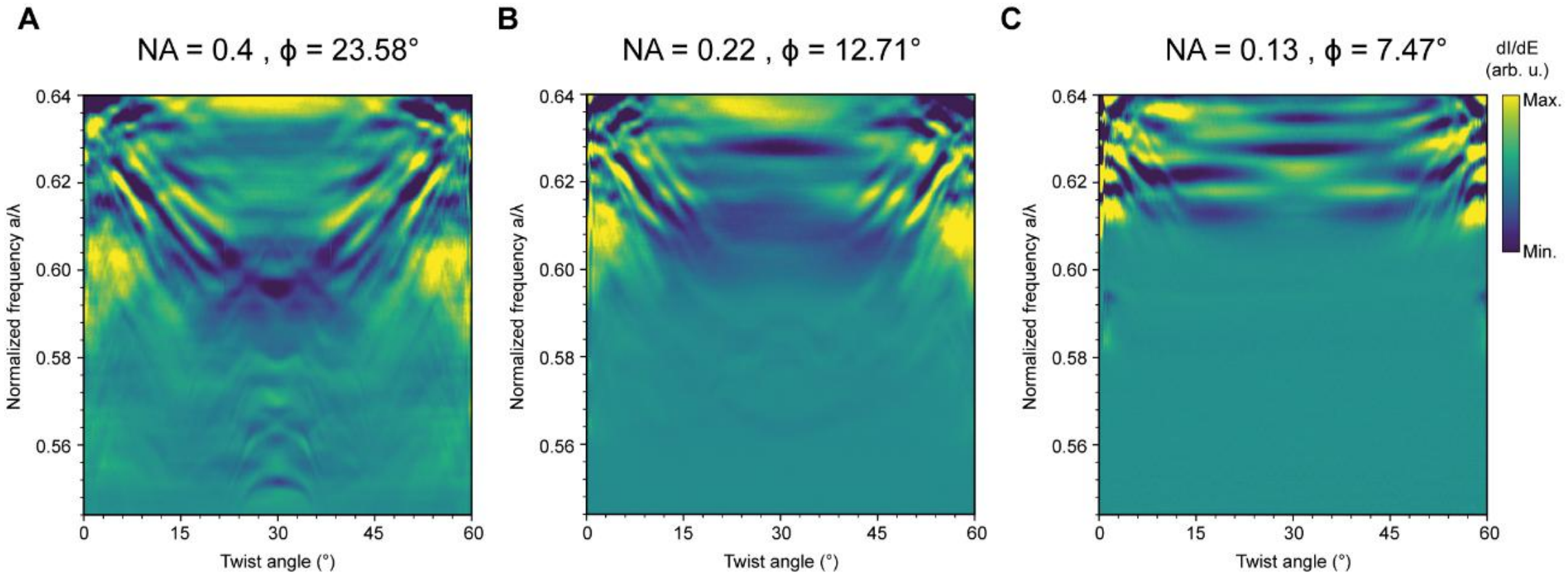

***Figure S14. Frequency-twist angle maps using objectives with varying numerical aperture.*** *Spectral derivative of the frequency–twist-angle response acquired with the microscope aperture diaphragm fully open using (A) a 20× objective (NA=0.40), (B) a 10× objective (NA=0.22), and (C) a 5× objective (NA=0.13). As the numerical aperture decreases, the accessible distribution of incident in-plane momenta narrows and the large-angle resonance manifold becomes progressively weaker, becoming strongly suppressed for NA=0.13.*

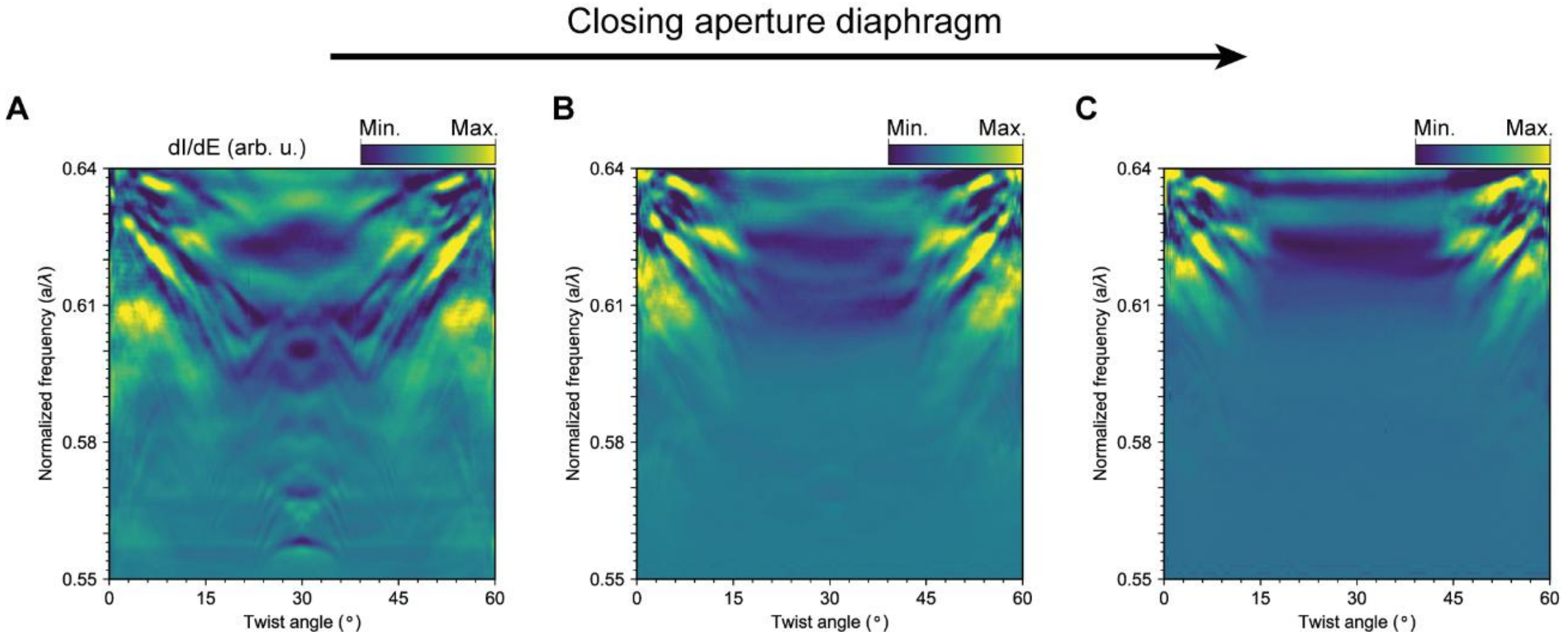

***Figure S15. Tuning the effective numerical aperture using the diaphragm aperture.***
*Spectral derivative of the energy–twist-angle response acquired with the 20× objective (NA = 0.40) and Fiber 1, with the microscope aperture diaphragm **(A)** fully open, **(B)** partially closed, and **(C)** maximally closed. Closing the diaphragm reduces the effective numerical aperture and narrows the distribution of incident in-plane momenta. The resonance manifold observed at large twist angles becomes progressively weaker and is strongly suppressed at the smallest aperture.*

# S11. Quasi-BIC response for consecutive instances of rotational alignment

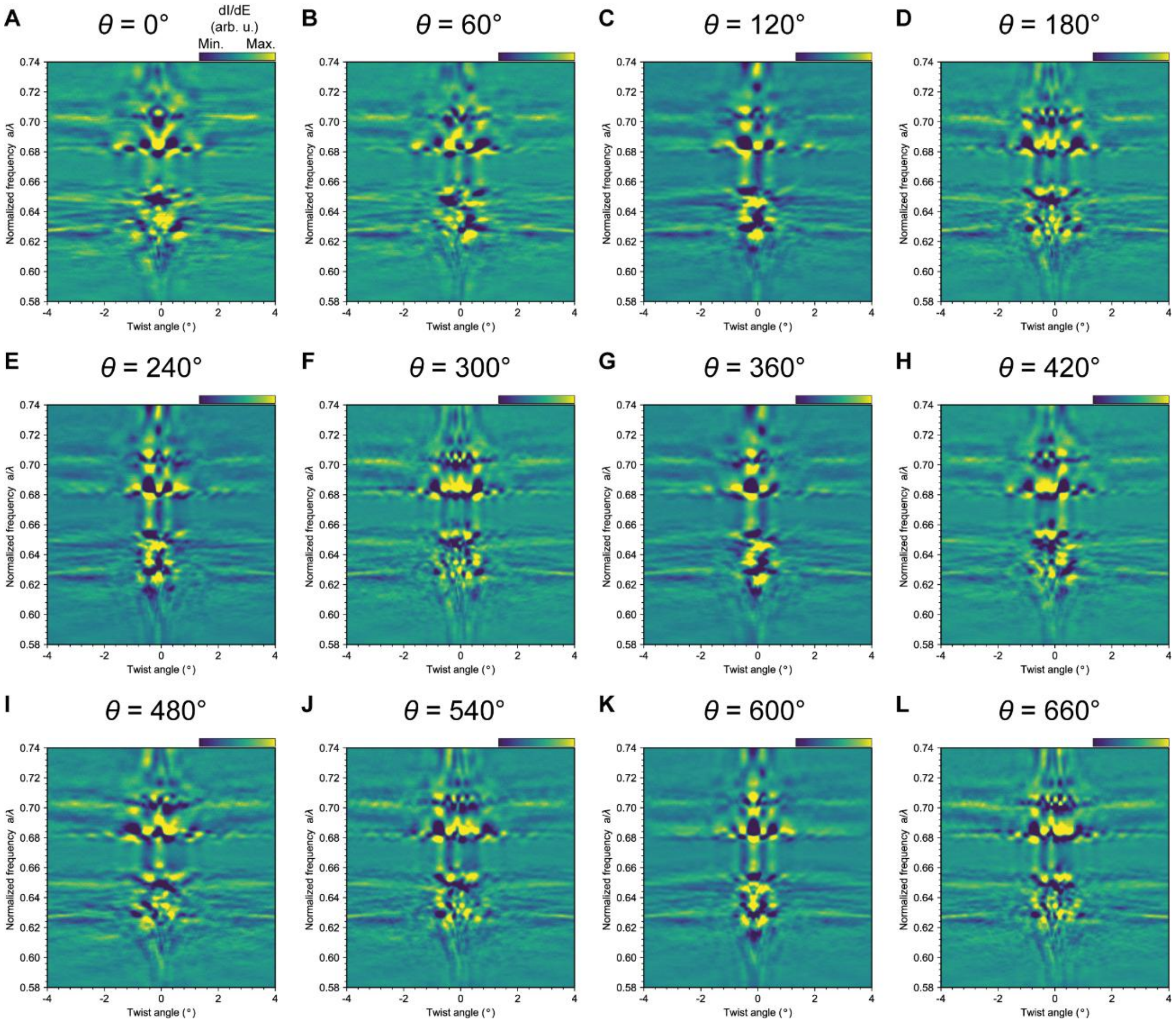

***Figure S16 Quasi-BIC response for consecutive instances of $\theta = 0°$.*** *Spectral derivative (dI/dE) of the frequency-twist angle response for twisted PhC slabs near $\theta = 0°$ for 12 consecutive instances. The localized signal at $|\theta| < 1°$ persists, but its fine structure changes every instance, since the stacking registry has been modified due to the finite eccentricity in the rotation of the bottom PhC slab.*

# S12. Signal post-processing

To systematically isolate twist-modulated moiré resonances from Fabry-Perot (FP) interference fringes and twist-independent guided mode resonances from the constituent PhC slabs, we implement a multi-stage digital signal processing pipeline. The raw reflectance intensity datasets, acquired as a function of photon energy ($E$) and twist angle ($\theta$), were transformed along both their spectral and angular coordinate axes to isolate dispersive features.

**Spectral Conditioning and Differentiation**: High-frequency electronic and detector noise was minimized by applying a centered rolling-average low-pass filter along the spectral axis with a window size of 10 data points. To eliminate the broad, slowly varying spectral background introduced by the illumination source and unmodulated diffuse scattering, we compute the first and second-order numerical derivative of the intensity with respect to energy ($dI/dE$ and $d^2I/d^2E$). This operation selectively amplifies sharp resonant peaks, flattening the global spectral baseline.

**Angular Background Subtraction**: While spectral differentiation successfully isolates sharp modes, it cannot differentiate between twist-dependent moiré states and static, twist-independent optical features (such as single-slab PhC modes or FP fringes). As these features remain invariant with respect to the twist angle, they appear as rigid horizontal lines of elevated intensity at constant $E$. To selectively suppress these non-dispersive contributions, an angular background correction was applied to individual spectral slices. For each discrete energy coordinate $E$, the intensity profile across all sampled twist angles, $I(\theta)|_E$, was fitted with a second-degree polynomial:

$$P_2(\theta) = c_2\theta^2 + c_1\theta + c_0$$

where $c_2$, $c_1$ and $c_0$ represent the polynomial regression coefficients.

Because dispersive moiré resonances are highly localized in angle at any given energy slice, they are not influenced by the broad quadratic fit. The calculated baseline $P_2(\theta)$ was subsequently subtracted from the slice:

$$I'(\theta)|_E = I(\theta)|_E - P_2(\theta)$$

# S13. Computational methods

Unless stated otherwise, frequencies are reported as the normalized frequency $f = a/\lambda = \omega a/(2\pi c)$, and in-plane wavevectors are expressed in units of $2\pi/a$, where $a = 400$ nm is the lattice constant. Bold lowercase symbols denote reciprocal vectors of an individual photonic crystal (PhC), whereas bold uppercase symbols denote moiré reciprocal vectors. The integer pair $(i, j)$ denotes the coordinates of a moiré reciprocal vector. The indices $(m, n)$ denote reciprocal-lattice coordinates of an individual PhC, $\ell = 1,2$ labels the layer, $\nu$ labels a photonic band, and $(r, s)$ are used for numerical quadrature.

## S13.1. Reciprocal-lattice and moiré-vector conventions

Each PhC consists of a triangular lattice of circular air holes in a $\mathrm{Si_3N_4}$ membrane. We choose the real-space primitive vectors

$$\mathbf{a}_1 = a(1,0), \qquad \mathbf{a}_2 = a\left(-\frac{1}{2}, \frac{\sqrt{3}}{2}\right).$$

The corresponding reciprocal vectors, after normalization by $2\pi/a$, are

$$\mathbf{g}_1 = \left(1, \tfrac{1}{\sqrt{3}}\right), \qquad \mathbf{g}_2 = \left(0, \tfrac{2}{\sqrt{3}}\right).$$

The physical reciprocal vectors are $(2\pi/a)\mathbf{g}_1$ and $(2\pi/a)\mathbf{g}_2$. A general reciprocal-lattice vector of the fixed PhC is written as

$$\mathbf{g}_{m,n} = m\mathbf{g}_1 + n\mathbf{g}_2, \qquad m, n \in \mathbb{Z},$$

which satisfies

$$\left|\mathbf{g}_{m,n}\right| = \frac{2}{\sqrt{3}}\sqrt{m^2 + n^2 + mn}.$$

The corresponding vector of the rotated PhC is

$$\mathbf{g}'_{m,n}(\theta) = R(\theta)\mathbf{g}_{m,n} \ , \qquad R(\theta) = \begin{pmatrix} \cos\theta & -\sin\theta \\ \sin\theta & \cos\theta \end{pmatrix}.$$

The two primitive moiré reciprocal vectors are defined as the differences between corresponding reciprocal vectors of the two layers,

$$\mathbf{G}^{\theta}_{(1,0)} = \mathbf{g}_1 - \mathbf{g}'_1, \qquad \mathbf{G}^{\theta}_{(0,1)} = \mathbf{g}_2 - \mathbf{g}'_2,$$

where $\mathbf{g}'_1 = R(\theta)\mathbf{g}_1$ and $\mathbf{g}'_2 = R(\theta)\mathbf{g}_2$. A general moiré reciprocal vector is then

$$\mathbf{G}^{\theta}_{(i,j)} = i\mathbf{G}^{\theta}_{(1,0)} + j\mathbf{G}^{\theta}_{(0,1)}, \qquad i,j \in \mathbb{Z}.$$

Thus, $(i,j)$ are integer coordinates in the moiré reciprocal basis; they are not labels for independently selected vectors from the two PhC reciprocal lattices. This convention is used throughout the Main Text and Supporting Information.

The first moiré shell is generated by

$$\mathcal{S}_1 = \{(1,0), (0,1), (1,-1), (-1,0), (0,-1), (-1,1)\},$$

whereas the second shell is generated by

$$\mathcal{S}_2 = \{(1,1), (2,-1), (1,-2), (-1,-1), (-2,1), (-1,2)\}.$$

All six vectors within a given shell have the same magnitude and are related by the in-plane point-group symmetry of the triangular lattice. We use $\mathbf{G}^{\theta}_{(1,0)}$ and $\mathbf{G}^{\theta}_{(1,1)}$ as representative first- and second-shell vectors, respectively. In particular,

$$\mathbf{G}^{\theta}_{(1,1)} = \mathbf{G}^{\theta}_{(1,0)} + \mathbf{G}^{\theta}_{(0,1)} = (\mathbf{g}_1 + \mathbf{g}_2) - (\mathbf{g}'_1 + \mathbf{g}'_2).$$

Because a triangular lattice is rotationally equivalent after $60^\circ$, the relevant angular distance from the nearest alignment is

$$\theta_{\text{eff}} = \min_{p \in \mathbb{Z}} |\theta - 60^\circ p|, \qquad 0 \le \theta_{\text{eff}} \le 30^\circ.$$

The magnitudes of the representative first- and second-shell vectors are

$$\left|\mathbf{G}^{\theta}_{(1,0)}\right| = \frac{4}{\sqrt{3}} \sin\left(\frac{\theta_{\text{eff}}}{2}\right),$$

$$\left|\mathbf{G}^{\theta}_{(1,1)}\right| = 4\sin\left(\frac{\theta_{\text{eff}}}{2}\right) = \sqrt{3}\left|\mathbf{G}^{\theta}_{(1,0)}\right|.$$

At $\theta_{\text{eff}} = 30^\circ$, these magnitudes are 0.5977 and 1.0353, respectively, in units of $2\pi/a$. For comparison, the distances from $\Gamma$ to the $M$ and $K$ points are $1/\sqrt{3} = 0.5774$ and $2/3 = 0.6667$ in the same units.

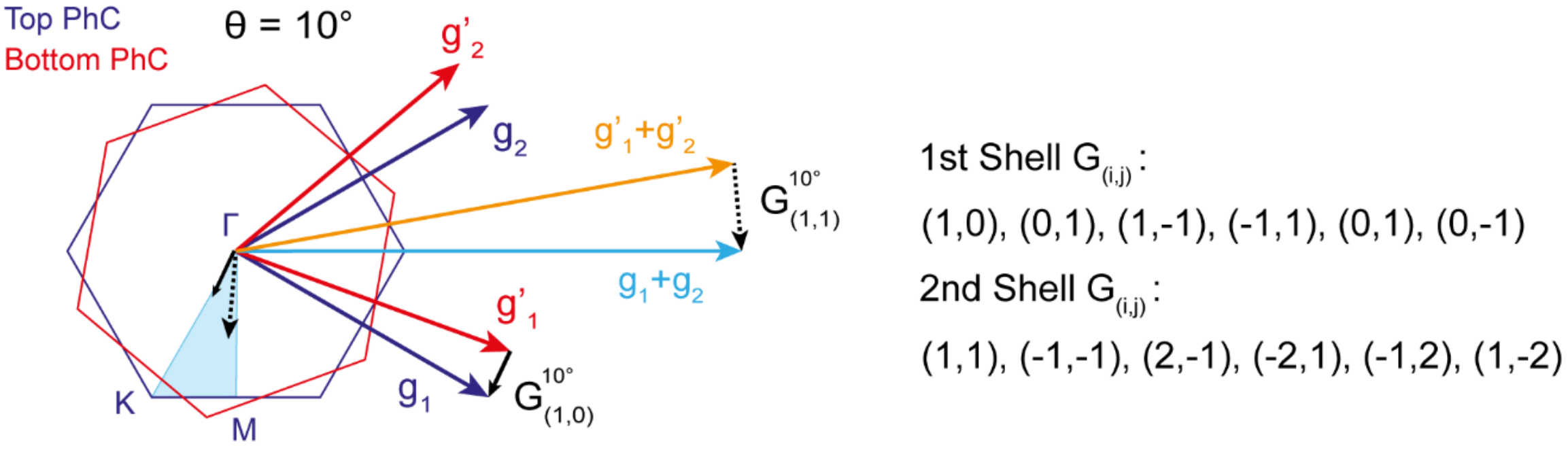

***Figure S17. First- and second-shell moiré reciprocal vectors.*** *Geometric construction of representative first- and second-shell moiré vectors at* $\boldsymbol{\theta = 10^\circ}$*. The first-shell vector is* $\boldsymbol{G}^{\boldsymbol{\theta}}_{(\mathbf{1,0})} = \boldsymbol{g}_{\mathbf{1}} - \boldsymbol{g'}_{\mathbf{1}}$*, whereas the second-shell vector is* $\boldsymbol{G}^{\boldsymbol{\theta}}_{(\mathbf{1,1})} = (\boldsymbol{g}_{\mathbf{1}} + \boldsymbol{g}_{\mathbf{2}}) - (\boldsymbol{g'}_{\mathbf{1}} + \boldsymbol{g'}_{\mathbf{2}})$*. The second-shell vector is reduced to the first Brillouin zone by subtracting an ordinary reciprocal-lattice vector and is then mapped into the irreducible Brillouin zone using the point-group symmetry of the equivalent-system dispersion.*

A moiré vector that extends outside the first Brillouin zone is reduced by subtracting a reciprocal-lattice vector of the individual PhC,

$$\widetilde{\mathbf{G}}^{\theta}_{(i,j)} = \mathbf{G}^{\theta}_{(i,j)} - \mathbf{g}_{m,n},$$

where $(m, n)$ is selected so that $\widetilde{\mathbf{G}}^{\theta}_{(i,j)}$ lies inside the first Brillouin zone. The reduced vector can subsequently be mapped into the irreducible Brillouin-zone wedge by a point-group operation. Reciprocal-lattice reduction and point-group mapping are distinct operations and are treated separately in the trajectory construction.

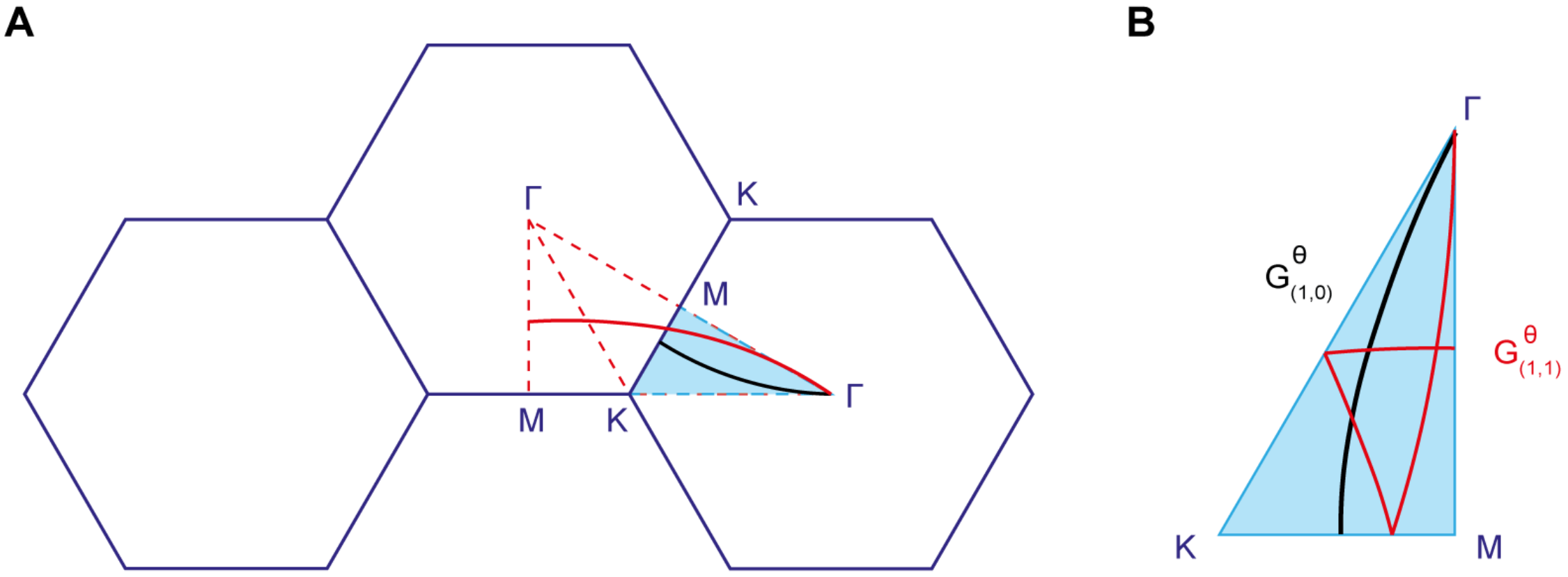

***Figure S18. Reciprocal-space trajectories of the first- and second-shell moiré vectors.*** *(A) Extended-zone trajectories of* $\boldsymbol{G}^{\boldsymbol{\theta}}_{(\mathbf{1},\mathbf{0})}$ *and* $\boldsymbol{G}^{\boldsymbol{\theta}}_{(\mathbf{1},\mathbf{1})}$ *for* $\mathbf{0}^{\circ} \leq \boldsymbol{\theta} \leq \mathbf{30}^{\circ}$*. The first-shell trajectory remains within the first Brillouin zone, whereas the larger second-shell vector enters neighboring zones. (B) Corresponding trajectories after reduction to the first Brillouin zone and mapping into its irreducible wedge.*

## S13.2. Momentum-folding correspondence

We interpret the twist-dependent resonances using the correspondence relation introduced by Lou *et al.* (*9*). The twisted bilayer is associated with an equivalent structure composed of one patterned PhC slab coupled to a homogeneous slab that represents the spatially averaged dielectric response of the partner layer. The resonances of the twisted structure are then related to the modes of this equivalent system evaluated at a twist-dependent in-plane momentum.

For incident in-plane momentum $\mathbf{k}_{\mathrm{inc}}$, the momentum sampled through the moiré channel $(i, j)$ is

$$\mathbf{k}^{\theta}_{i,j} = \mathbf{k}_{\mathrm{inc}} + \mathbf{G}^{\theta}_{(i,j)}.$$

The corresponding resonance frequencies are approximated by

$$f_{\nu,i,j}^{\mathrm{res}}(\theta) \simeq f_{\nu}^{\mathrm{eq}}\left[\mathrm{BZ}\left(\mathbf{k}_{\mathrm{inc}} + \mathbf{G}_{(i,j)}^{\theta}\right)\right], \tag{S1}$$

where $f_{\nu}^{\mathrm{eq}}(\mathbf{k})$ is the dispersion of band $\nu$ in the equivalent structure and $\mathrm{BZ}$ denotes reduction to the first Brillouin zone. At normal incidence $\mathbf{k}_{\mathrm{inc}} = 0$, so the first- and second-shell resonance maps are obtained from the trajectories of $\mathbf{G}_{(1,0)}^{\theta}$ and $\mathbf{G}_{(1,1)}^{\theta}$, respectively.

The first shell accounts for the X-shaped resonance cluster around $0^\circ$ that dominates the spectrum. However, the dense manifold observed near $30^\circ$ is not reproduced by the first-shell contribution alone and requires the folded second-shell trajectory, as discussed in Figures 3 and 4 of the Main Text.

### S13.3. Equivalent-system geometry and material parameters

The equivalent structure consists of a patterned $\mathrm{Si_3N_4}$ slab of thickness $t = 300$ nm in direct contact with a homogeneous slab of the same thickness. The homogeneous slab is assigned the fill-fraction-averaged permittivity of the patterned partner layer. The geometric and material parameters are summarized in Table S1.

The wavelength-dependent refractive index of $\mathrm{Si_3N_4}$ is represented by the single-pole Sellmeier relation (*66*),

$$n_{\mathrm{Si_3N_4}}^{2}(\lambda) = 1 + \frac{B\lambda^2}{\lambda^2 - C}, \qquad B = 2.8939, \qquad C = 0.019488\ \mu\mathrm{m}^2, \tag{S2}$$

with $\lambda$ expressed in micrometers. Evaluated at $\lambda = 615$ nm ($f \simeq 0.65$), this gives $n_{\mathrm{Si_3N_4}} = 2.013$ and $\varepsilon_{\mathrm{Si_3N_4}} = 4.05$.

For a triangular lattice of circular holes, the air fill fraction is

$$\eta_{\mathrm{air}} = \frac{2\pi}{\sqrt{3}}\left(\frac{r}{a}\right)^2 = 0.0567,$$

and the effective permittivity of the homogenized slab is

$$\varepsilon_{\mathrm{eff}} = (1 - \eta_{\mathrm{air}})\varepsilon_{\mathrm{Si_3N_4}} + \eta_{\mathrm{air}}\varepsilon_{\mathrm{air}}.$$

For $r/a = 0.125$ and $\varepsilon_{\mathrm{air}} = 1$, this gives $\varepsilon_{\mathrm{eff}} = 3.88$ and $n_{\mathrm{eff}} = 1.969$.

For the guided-mode expansion calculation, the stack is embedded in a symmetric cladding whose permittivity is the average of those of the PDMS superstrate and $\mathrm{SiO_2}$ underlayer,

$$n_{\mathrm{clad}} = \sqrt{\frac{n_{\mathrm{PDMS}}^2 + n_{\mathrm{SiO_2}}^2}{2}} = 1.44,$$

using $n_{\mathrm{PDMS}} = 1.42$ and $n_{\mathrm{SiO_2}} = 1.46$. The symmetric approximation restores a midplane mirror symmetry and permits the calculated modes to be separated by parity. Both parity sectors are retained in the band structure used for the correspondence map.

**Table S1. Parameters of the equivalent-system GME calculation.**

| Quantity | Symbol | Value |
| --- | --- | --- |
| Triangular lattice constant | $a$ | 400 nm |
| Hole radius / lattice constant | $r/a$ | 0.125 |
| Slab thickness / lattice constant | $t/a$ | 0.75 |
| Air fill fraction | $\eta_{\mathrm{air}}$ | 0.0567 |
| $\mathrm{SiN_x}$ permittivity at 615 nm | $\varepsilon_{\mathrm{SiN_x}}$ | 4.05 |

| Quantity | Symbol | Value |
| --- | --- | --- |
| Homogenized-slab permittivity | $\varepsilon_{\mathrm{eff}}$ | 3.88 |
| Symmetric cladding index | $n_{\mathrm{clad}}$ | 1.44 |

### S13.4. Guided-mode expansion and construction of the correspondence map

The equivalent-system dispersion $f_{\nu}^{\mathrm{eq}}(\mathbf{k})$ was calculated using the guided-mode expansion (GME) method implemented in the *Legume* package (*67*). The patterned slab is expanded in the guided modes of the corresponding unpatterned multilayer stack, while the periodic dielectric modulation couples the in-plane Fourier components. Radiative losses were included so that modes above the cladding light line are represented by complex frequencies $f_{\nu} - i\gamma_{\nu}$, with radiative linewidth $\Gamma_{\nu} = 2\gamma_{\nu}$.

The reciprocal-space basis was truncated at $g_{\mathrm{max}} = 4$, corresponding to 43 reciprocal vectors in the adopted implementation. Increasing the cutoff changed the calculated frequencies by less than $3 \times 10^{-4}$ in normalized-frequency units over the experimental window. The dispersion was calculated along the path $\Gamma \rightarrow M \rightarrow K \rightarrow \Gamma$, using 256 sampled points per segment. In fractional reciprocal coordinates, $M = (1/2,0)$ and $K = (2/3,-1/3)$, where $\mathbf{k} = k_1\mathbf{g}_1 + k_2\mathbf{g}_2$.

### S13.5. Radial approximation used in the present implementation

The correspondence relation of Eq. S1 depends on the full in-plane vector. In the present implementation, however, the GME dispersion was available along the high-symmetry path rather than on a dense two-dimensional momentum grid. We therefore used a radial approximation: for each folded moiré momentum, the calculated bands were sampled at all points of the $\Gamma - M - K - \Gamma$ path with the same magnitude,

$$|\mathbf{k}| = \left|\mathrm{BZ}\left(\mathbf{G}_{(i,j)}^{\theta}\right)\right|.$$

The band frequencies on each path segment were interpolated with cubic splines. This approximation retains the experimentally relevant radial evolution of the sampled momentum while neglecting residual azimuthal anisotropy. The first- and second-shell trajectories were treated independently, and all intersections with the high-symmetry path were retained. The map was assembled on a uniform angular grid with $\Delta\theta = 0.2^\circ$ over $0^\circ \leq \theta \leq 120^\circ$. The $60^\circ$ recurrence follows from the $C_6$ rotational equivalence of the triangular lattices.

A direct evaluation of the GME modes at the folded vector trajectories would remove the radial approximation. The current procedure was retained here because it reproduces the principal experimental trajectories while remaining consistent with the calculations used in the Main Text.

## S13.6. Second-shell contribution

The relative strength of the different reciprocal harmonics depends on the Fourier transform of the circular-hole profile. For a reciprocal-vector magnitude $G$, the normalized geometric form factor is

$$F(G) = \frac{2J_1(Gr)}{Gr},$$

where $J_1$ is the first-order Bessel function and $G$ has units of inverse length. For $r/a = 0.125$, the form factor decreases from $F(G_1) = 0.901$ for the first reciprocal shell to $F(G_2) = 0.722$ for the second. The second-shell dielectric harmonic is therefore approximately 20% weaker in amplitude than the first-shell harmonic, rather than being strongly suppressed.

In the presence of a finite low-index gap between the two PhC slabs, higher-order spatial harmonics are markedly suppressed, as their fields decay more rapidly away from the patterned layer. For an evanescent Fourier component, the field amplitude across a gap of thickness d scales approximately as

$$E_{\boldsymbol{G}}(d) = E_{\boldsymbol{G}}(0)e^{-\kappa_{\boldsymbol{G}} d} ,$$

where the decay constant $\kappa_{\boldsymbol{G}}$ increases with the in-plane momentum $|\mathbf{G}|$. Since the second reciprocal moiré shell has a larger momentum than the first, $\kappa_2 > \kappa_1$, and its interlayer coupling is attenuated more strongly.

For example, at $a/\lambda = 0.55$, a hypothetical 50 nm air gap would introduce an additional attenuation factor of approximately 0.6 for the second shell relative to the first shell. In our experiment, since the two PhC slabs are nominally in direct contact, this gap-induced exponential attenuation is absent.

## S13.7. Registry-dependent RCWA calculations near alignment

We calculated the optical response of the stacked bilayer under normal-incidence illumination, considering an in-plane relative displacement between them. We performed the calculations using the GRCWA implementation developed by Jin and Fan (*68*), using the parameters presented in Table S2. Starting from the configuration in which the two layers perfectly overlap, we systematically investigated the effect of introducing relative displacements along the $x$ axis while keeping the $y$ coordinate fixed, and vice versa. For each displacement direction, we evaluated the response under excitation with both TE (along the $x$ axis) and TM (along the $y$ axis) polarization.

For every configuration, we computed reflectance spectra over the wavelength range of interest, from $\lambda = 520$ nm ($a/\lambda \approx 0.77$) to $\lambda = 710$ nm ($a/\lambda \approx 0.56$), using 1001 wavelength points, with the lateral displacement between layers scanned in steps of 2 nm. We performed the simulations using a truncation of 100 Fourier orders, and discretized the dielectric function of each patterned layer on a real-space grid of $500 \times 500$ points. To validate the numerical approach, we benchmarked the optical response of the perfectly overlapping bilayer against finite-element simulations performed with COMSOL. We obtained excellent agreement between the two methods, confirming the accuracy of the RCWA implementation. Following this validation step, we carried out all subsequent calculations using RCWA owing to its significantly higher computational efficiency. The resulting spectra were used to construct the colormaps presented in the Main Text, revealing the emergence of the quasi-BIC modes as the relative displacement between the slabs increases.

To further investigate the quasi-BICs observed experimentally and identified in the numerical colormaps, we focused on a representative configuration corresponding to displacements along the $x$ axis under TM illumination. In particular, we analyzed the resonance appearing around 570 nm. For the displacements reported in Fig. 5G, the reflectance spectra were recalculated using a finer spectral sampling in the vicinity of the resonance to ensure that its lineshape was fully resolved.

### S13.8. Extended-RCWA cross-check and finite-NA averaging

As an independent numerical cross-check of the correspondence model, we calculated the twist-dependent reflectance of the full multilayer stack using the extended RCWA formalism for incommensurate bilayers implemented in *Khepri*. The simulated structure was PDMS / patterned $\mathrm{Si_3N_4}$ / patterned $\mathrm{Si_3N_4}$ / $\mathrm{SiO_2}$ / $\mathrm{Si}$, with one patterned layer fixed and the other rotated by $\theta$. Unlike the correspondence calculation, this approach solves the electromagnetic scattering problem directly for the two rotated reciprocal lattices.

Each layer was expanded using reciprocal vectors $\mathbf{g}_{m,n}^{(\ell)}$ satisfying $|m|, |n| \leq p$, with $p = 1$ in the calculations shown here. This corresponds to nine input reciprocal vectors per layer. The internal combined basis and matrix assembly follow the extended-RCWA implementation and were not inferred from the single-layer plane-wave count.

For each frequency and twist angle, the calculation was performed for two orthogonal incident polarizations. The quantity reported in this cross-check is the polarization-averaged total reflectance,

$$R_{\mathrm{avg}} = \frac{R_{\mathrm{TE}} + R_{\mathrm{TM}}}{2}.$$

This observable is not identical to the cross-polarized experimental channel and is therefore used to compare resonance positions and the overall momentum-dependent structure, rather than absolute resonance amplitudes.

**Table S2. Parameters of the full-stack RCWA calculations.**

| Layer | Material | Thickness and optical model |
| --- | --- | --- |
| Incident medium | PDMS | Semi-infinite; $n_{\mathrm{PDMS}} = 1.42$ |
| Slab 1 | Patterned $SiN_x$ | $t/a = 0.75$ (300 nm); Sellmeier model of Eq. S2 |
| Slab 2 | Patterned $SiN_x$ | Same as slab 1; rotated or laterally displaced as specified |
| Buffer | $SiO_2$ | $t/a = 0.725$ (290 nm); $n_{\mathrm{SiO_2}} = 1.46$ |
| Substrate | Si | Semi-infinite; wavelength-dependent complex refractive index |

## S13.9. Finite illumination numerical aperture

To model the finite illumination numerical aperture, the calculated reflectance was averaged over incident in-plane momenta within the pupil. The maximum physical in-plane momentum is

$$k_{\mathrm{NA}}(f) = \frac{2\pi}{\lambda}\mathrm{NA} = \frac{2\pi}{a} f\ \mathrm{NA}.$$

In the normalized units used throughout this section,

$$\kappa_{\mathrm{NA}}(f) \equiv \frac{k_{\mathrm{NA}}}{2\pi/a} = f\ \mathrm{NA}.$$

The pupil was sampled with Gauss-Legendre quadrature in the radial coordinate and uniform sampling in azimuth. For radial nodes $\xi_r \in [-1,1]$ and $N_\phi$ azimuthal points,

$$\kappa_r^{(r)} = \frac{\kappa_{\mathrm{NA}}(f)}{2}(\xi_r + 1), \qquad \phi_s = \frac{2\pi s}{N_\phi},$$

with $r = 1, \ldots, N_r$ and $s = 0, \ldots, N_\phi - 1$. The weights include the radial Jacobian and are normalized so that $\sum_{r,s} w_{r,s} = 1$.

For each pupil point, the normalized in-plane vector $(\kappa_x, \kappa_y)$ was converted into an incidence direction in PDMS according to

$$\theta_{\mathrm{inc}}^{(r,s)} = \arcsin\left(\frac{\kappa_r^{(r)}}{n_{\mathrm{PDMS}} f}\right), \qquad \phi_{\mathrm{inc}}^{(r,s)} = \phi_s.$$

The finite-NA reflectance was then calculated as

$$R(\theta, f) = \sum_{r,s} w_{r,s} \frac{R_{\mathrm{TE}}^{(r,s)}(\theta, f) + R_{\mathrm{TM}}^{(r,s)}(\theta, f)}{2}.$$

For the NA = 0.40 objective used in the Main Text, we used $N_r = 3$ radial nodes and $N_\phi = 6$ azimuthal points, corresponding to 18 incidence directions for each $(\theta, f)$ pair. This procedure models the illumination cone. The collection aperture is not treated as a separate angular filter in these calculations.

The raw RCWA maps contain a broad, nearly twist-independent Fabry-Perot background from the multilayer stack. To emphasize the twist-dependent resonances, we subtract at each frequency the median reflectance over the complete angular sweep.

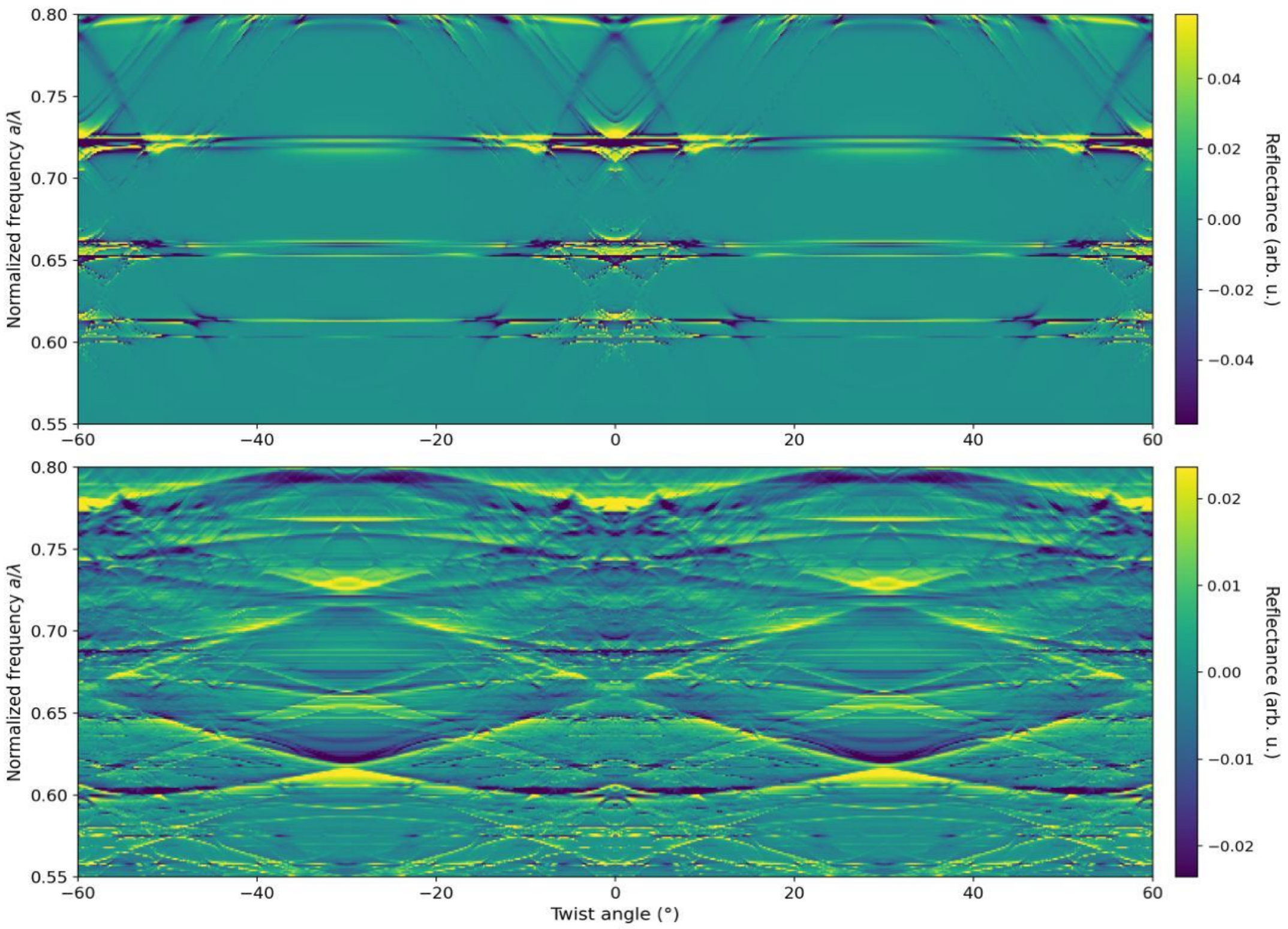

***Figure S19. Effect of finite illumination NA in the extended-RCWA calculation.*** *Background-subtracted frequency-twist-angle reflectance maps calculated at normal incidence (top) and after averaging over an illumination cone with NA = 0.40 (bottom). The finite-NA average broadens the accessible in-plane momentum range and increases the number of visible twist-dependent resonances. The calculated quantity is polarization-averaged total reflectance and is used as a qualitative cross-check of the measured cross-polarized maps.*